\documentclass[11pt,a4paper]{article}

\usepackage{authblk}
\usepackage[T1]{fontenc}
\usepackage{lmodern}
\usepackage[margin=27mm]{geometry}
\usepackage{microtype}

\usepackage{amsmath,amssymb,amsthm,mathtools}
\usepackage{physics}
\usepackage{graphicx}
\usepackage{subfig}
\usepackage{tikz}
\usepackage{booktabs}
\usepackage{algorithm}
\usepackage{algpseudocode}
\usepackage{thm-restate}
\usepackage{verbatim}
\usepackage{etoolbox}
\usepackage[section]{placeins}
\usepackage[colorlinks,linkcolor=blue,citecolor=blue]{hyperref}

\newcommand\TitleFont{\LARGE}
\newcommand\TitleWidth{1.1\textwidth}

\newcommand\AffilWidth{\textwidth}

\makeatletter
\newcommand\tb@narrow[1]{%
  \advance\leftskip by \dimexpr(\linewidth-#1)/2\relax
  \advance\rightskip by \dimexpr(\linewidth-#1)/2\relax}
\patchcmd{\@maketitle}{{\LARGE \@title \par}}{{\TitleFont\tb@narrow{\TitleWidth}\@title\par}}
  {}{\PackageWarningNoLine{main}{The title size and width were not changed}}
\patchcmd{\@maketitle}{\@author}{\tb@narrow{\AffilWidth}\@author}
  {}{\PackageWarningNoLine{main}{The width of the affiliations was not changed}}
\@ifundefined{newcounteralias}{}{%
  \renewcommand\thmt@autorefsetup{%
    \@xa\def\csname\thmt@envname autorefname\@xa\endcsname\@xa{\thmt@thmname}}%
}
\makeatother

\theoremstyle{plain}
\newtheorem{theorem}{Theorem}[section]
\newtheorem{proposition}[theorem]{Proposition}
\newtheorem{lemma}[theorem]{Lemma}

\theoremstyle{definition}
\newtheorem{definition}[theorem]{Definition}
\theoremstyle{remark}
\newtheorem{remark}[theorem]{Remark}
\numberwithin{equation}{section}

\newcommand{\ff}{\mathbb{F}_2}
\newcommand{\cc}{\mathbb{C}}
\newcommand{\ii}{\mathrm{i}}
\newcommand{\ee}{\mathbf{e}}
\newcommand{\uu}{\mathbf{u}}
\newcommand{\vv}{\mathbf{v}}
\newcommand{\ww}{\mathbf{w}}
\newcommand{\xx}{\mathbf{x}}
\newcommand{\yy}{\mathbf{y}}
\newcommand{\zz}{\mathbf{z}}
\newcommand{\bb}{\mathbf{b}}
\newcommand{\one}{\mathbf{1}}
\newcommand{\zero}{\mathbf{0}}
\newcommand{\calC}{\mathcal{C}}
\newcommand{\calI}{\mathcal{I}}
\newcommand{\calL}{\mathcal{L}}
\newcommand{\CNOT}{\mathsf{CNOT}}
\newcommand{\CZ}{\mathsf{CZ}}
\newcommand{\cx}{\mathsf{CNOT}}
\newcommand{\cz}{\mathsf{CZ}}
\newcommand{\Alt}{\mathrm{Alt}}
\DeclareMathOperator{\GL}{GL}

\date{}
\begin{document}
 
\title{The worst-case depth of Clifford circuits is asymptotically $4n/\log_2 n$}
\hypersetup{pdftitle={The worst-case depth of Clifford circuits is asymptotically 4n/log2 n}}

\author[1,2]{Shiro Tamiya}
\affil[1]{Photon Science Center, Graduate School of Engineering, \mbox{The University of Tokyo}}
\affil[2]{Department of Applied Physics, Graduate School of Engineering, \mbox{The University of Tokyo}}
 
\maketitle
 
\begin{abstract}
Clifford circuits are ubiquitous in quantum information science, making the synthesis of Clifford operators into shallow circuits an important task.
With all-to-all connectivity and without auxiliary qubits, the worst-case depth of $n$-qubit Clifford circuits, counted in CNOT-gate layers, is known to grow as $\Theta(n/\log n)$, but the leading constant has not been determined.
Here we prove that every $n$-qubit Clifford operator can be synthesized in depth $(4+o(1))n/\log_2 n$, which matches a known lower bound and thus determines the leading constant.
To achieve this depth, we reduce the synthesis of Clifford circuits to register additions, which add parities of one half of the qubits to the other half, and we develop an asymptotically depth-optimal synthesis of register additions.
Beyond the asymptotic bound, we provide a heuristic variant of our synthesis algorithm and obtain shallower circuits than the construction of Maslov and Zindorf [IEEE Trans.\ Quantum Eng.\ 3, 1 (2022)] for uniformly sampled Clifford operators on $16$ to $4096$ qubits.
At $4096$ qubits, our heuristic algorithm reduces the average depth by $64\%$.
\end{abstract}
 
\section{Introduction}

The Clifford group, generated by the Hadamard, phase, and CNOT gates, plays an important role in quantum computation and quantum information.
The Clifford group is not universal for quantum computation, and a classical computer can efficiently simulate Clifford circuits acting on stabilizer states~\cite{Gottesman_1997,Aaronson_2004}.
However, supplemented with magic states, Clifford circuits give universal quantum computation~\cite{Tamiya_2026,Yamasaki_2024,Nguyen_2025}.
The magic states are prepared by magic-state distillation, which uses Clifford circuits~\cite{Bravyi_2005,Wills_2025,Nguyen_2025}.
The encoding circuits of stabilizer codes are Clifford circuits, and low-depth random Clifford circuits give quantum error-correcting codes~\cite{Brown_2013,Gullans_2021,Darmawan_2024,Liu_2026,Gottesman_1997}.
Moreover, uniformly random Clifford operators form exact unitary $2$- and $3$-designs~\cite{Dankert_2009,Webb_2016,Zhu_2017} and can be sampled efficiently~\cite{Koenig_2014,Bravyi_2021}.
These properties make Clifford circuits a standard tool for randomized benchmarking of quantum gates~\cite{Knill_2008,Magesan_2012,Helsen_2019,Proctor_2019} and for estimating properties of quantum states and processes~\cite{Huang_2020,Park_2025,Li_2025}.
Clifford circuits also have applications in quantum communication~\cite{Hayden_2008,Dupuis_2010,Gu_2026} and quantum cryptography~\cite{Aharonov_2017,DiVincenzo_2002}, while random circuits provide models of information recovery after scrambling~\cite{Hayden_2007} and entanglement growth~\cite{Nahum_2017}.

Running a Clifford operator on a quantum computer requires a circuit of elementary gates that implements the operator, and finding such a circuit is called circuit synthesis~\cite{Barenco_1995,Shende_2006,Dawson_2006}.
Gates on disjoint qubits can act in one layer, which takes one time step, and the execution time of a circuit equals its depth, i.e., its number of layers.
Synthesizing Clifford operators into shallow circuits shortens the execution of these operators and lowers the cost of implementing the applications above.
We thus study the worst-case depth of $n$-qubit Clifford circuits, i.e., the smallest depth that suffices for implementing every $n$-qubit Clifford operator.

For the number of gates, Ref.~\cite{Patel_2008} obtained an upper bound of $O(n^2/\log n)$ for linear reversible transformations using only CNOT gates, and Ref.~\cite{Aaronson_2004} obtained the same order for Clifford operators.
Canonical forms decompose a Clifford operator into a few structured circuits~\cite{Maslov_2018,Bravyi_2021}.
With all-to-all connectivity (i.e., a CNOT gate can act on any pair of qubits in one time step) and no auxiliary qubits, Ref.~\cite{Jiang_2020} showed that the worst-case depth is $\Theta(n/\log n)$ for both linear reversible transformations and Clifford operators.
Upper bounds linear in $n$ with explicit constants appear in Refs.~\cite{Brugiere_2021,Maslov_2022}.
For Clifford operators, Ref.~\cite{Malcolm_2026} obtained the lower bound $(4-o(1))n/\log_2 n$ by counting circuits of one- and two-qubit Clifford gates, but no upper bound with this leading constant was known.

We close this gap by constructing circuits of depth at most $(4+o(1))n/\log_2 n$ for every $n$-qubit Clifford operator, with a randomized classical algorithm that finds such circuits in expected polynomial time.
Our upper bound matches the lower bound of Ref.~\cite{Malcolm_2026} in the leading constant, showing that the worst-case depth of $n$-qubit Clifford operators is asymptotically $4n/\log_2 n$.
The same construction gives the optimal leading constants $2$ for CNOT circuits and $1$ for CZ circuits and stabilizer state preparation, the latter of which can be used for Hamiltonian simulation~\cite{van_den_Berg_2020,Miller_2024}.
Following the canonical form of Ref.~\cite{Bravyi_2021}, we decompose a Clifford operator into two triangular CNOT circuits and two CZ circuits, up to single-qubit gates and a qubit permutation, and split each of these circuits recursively into register additions, which add to each qubit of one register the parity of a fixed set of qubits of another register in the computational basis.
All four results rest on the register addition, which we implement in depth at most $(1+o(1))m/\log_2 m$ on two $m$-qubit registers.
This implementation gives depth at most $(1+o(1))n/\log_2 n$ for each of the four circuits, and the four circuits together give the leading constant $4$.
Register additions also appear as subroutines in Refs.~\cite{Jiang_2020,Brugiere_2021,Maslov_2022}, so our implementation of this primitive may also reduce the depth of those constructions.

We also design a heuristic synthesis algorithm based on the register addition and without a worst-case guarantee. 
The heuristic uses the same canonical form, but in each layer a maximum matching chooses the gates between two registers.
In our experiments, the heuristic produces shallower circuits than the construction of Ref.~\cite{Maslov_2022} on every tested uniformly sampled Clifford operator on $16$ to $4096$ qubits.
At $4096$ qubits, the heuristic reduces the average depth by $64\%$ relative to our implementation of that construction.
As a result, our asymptotically depth-optimal synthesis of register additions gives not only the leading constant $4$ but also an algorithm that performs well in finite-size Clifford-circuit synthesis.
Our results can form a basis for lowering the cost of implementing the applications of Clifford circuits in quantum information science.

The rest of this paper is organized as follows.
In Sec.~\ref{sec:preliminaries}, we fix the notation and the circuit model.
In Sec.~\ref{sec:main result}, we state the main result and outline the proof, which splits the four circuits of the canonical form recursively into register additions.
In Sec.~\ref{sec:synthesis of a register addition}, we give a synthesis algorithm for register additions in the optimal depth $(1+o(1))m/\log_2 m$.
In Sec.~\ref{sec:worst-case-depths}, we prove the main result.
In Sec.~\ref{sec:numerics}, we identify what limits the construction of Sec.~\ref{sec:synthesis of a register addition} at finite sizes, give a heuristic, and present numerical experiments.
In Sec.~\ref{sec:conclusion}, we summarize our results.

\section{Preliminaries}
\label{sec:preliminaries}
In Sec.~\ref{subsec:binary}, we fix the notation for binary vectors and matrices, and in Sec.~\ref{subsec:circuit-model}, we define the circuit model and the worst-case depths.

\subsection{Binary vectors and matrices}
\label{subsec:binary}
Let $\ff$ be the field with elements $\{0,1\}$.
For positive integers $m$ and $n$, $\ff^{m\times n}$ denotes the set of $m\times n$ matrices over $\ff$, and $\ff^{m}\coloneqq \ff^{m\times 1}$.
For a positive integer $n$, define $[n]\coloneqq \{1,\ldots,n\}$.
For $\xx,\yy\in \ff^n$, the sum $\xx+\yy$ is elementwise addition modulo two, and $\xx^\top\yy\coloneqq\sum_{i=1}^nx_i y_i$ is the inner product, where $(\cdot)^{\top}$ denotes the transpose.
For $A\in\ff^{m\times n}$, $A_{i,j}$ denotes its $(i,j)$ entry, $A_{i,*}\in\ff^{1\times n}$ its $i$-th row, and $A^\top\in\ff^{n\times m}$ its transpose, i.e., $(A^\top)_{i,j}=A_{j,i}$.

For $i\in[m]$, $\ee_i\in\ff^m$ denotes the vector whose $i$-th entry is $1$ and whose other entries are $0$.
For $J\subseteq [m]$, $\mathbf{1}_J\coloneqq \sum_{i\in J}\ee_i\in\ff^{m}$ is the indicator vector of $J$.
For $A\in{\ff^{m\times n}}$ and $B\in\ff^{m'\times n'}$, the direct sum of $A$ and $B$ is the block-diagonal matrix $A\oplus B\coloneqq\begin{bmatrix}A&0\\0&B\end{bmatrix}\in\ff^{(m+m')\times(n+n')}.
$
The general linear group $\GL(n,2)$ is the group of invertible matrices in $\ff^{n\times n}$ under matrix multiplication, and $\mathcal{L}_n\coloneqq\qty{L\in\ff^{n\times n}  \colon L_{i,i}=1 \text{ for all } i\in[n],\ L_{i,j}=0 \text{ for all } i<j}$
is its subgroup of lower triangular matrices with all diagonal entries equal to~$1$.

\subsection{Circuit model}
\label{subsec:circuit-model}
We consider exact synthesis of $n$-qubit Clifford operators with all-to-all connectivity and without auxiliary qubits or measurements.
Each circuit line representing a qubit is referred to as a \textit{wire}.
A \textit{register} is an ordered collection of distinct qubits.
Let $\{\ket{0},\ket{1}\}$ be the computational basis of the single-qubit Hilbert space $\cc^2$, and let $I$ be the identity operator on $\cc^2$.
For $\xx=(x_1,\dots,x_n)\in\ff^n$ define $\ket{\xx}\coloneqq\ket{x_1}\otimes\cdots\otimes\ket{x_n}$.
These states form the computational basis of the $n$-qubit Hilbert space $\qty(\cc^2)^{\otimes n}$.
On a register of $s$ qubits, the computational basis state $\ket{\xx}=\ket{x_1}\otimes \cdots\otimes\ket{x_s}$ has \textit{basis label} $\xx\in\ff^s$, a column vector with entries in register order.
When the register is in this state, we say that its $i$-th wire holds the bit $x_i$.
For a single-qubit operator $U$ and $j\in\{1,\dots,n\}$, we define $U_j\coloneqq I^{\otimes(j-1)}\otimes U\otimes I^{\otimes(n-j)}$ for $U$ acting on the $j$-th qubit.

In the computational basis, the single-qubit Pauli operators are
\begin{equation*}
X\coloneqq\begin{bmatrix}0&1\\1&0\end{bmatrix},\quad
Y\coloneqq\begin{bmatrix}0&-\ii\\\ii&0\end{bmatrix},\quad
Z\coloneqq\begin{bmatrix}1&0\\0&-1\end{bmatrix},
\end{equation*}
where $\ii$ is the imaginary unit.
The $n$-qubit Pauli group is
\begin{equation*}
\mathcal{P}_n\coloneqq\qty{\alpha P_1\otimes\cdots\otimes P_n : \alpha\in\{\pm1,\pm\ii\},\ P_1,\dots,P_n\in\{I,X,Y,Z\}},
\end{equation*}
and its elements are called $n$-qubit Pauli operators.

We use the Hadamard gate $H$ and the phase gate $S$,
\begin{equation*}
H\coloneqq\frac{1}{\sqrt{2}}\begin{bmatrix}1&1\\1&-1\end{bmatrix},\quad
S\coloneqq\begin{bmatrix}1&0\\0&\ii\end{bmatrix},
\end{equation*}
and, for different $i,j\in[n]$, the controlled-NOT gate $\CNOT_{i\to j}$ with control $i$, target $j$ and the controlled-$Z$ gate $\CZ_{i,j}$, defined by
\begin{equation*}
\CNOT_{i\to j}\ket{\xx}=\ket{\xx+x_i\ee_j},\qquad
\CZ_{i,j}\ket{\xx}=(-1)^{x_ix_j}\ket{\xx},
\end{equation*}
for $\xx\in\ff^n$.
Note that $\CZ_{i,j}=\CZ_{j,i}=H_j\CNOT_{i\to j}H_j$.
The $n$-qubit \textit{Clifford group} $\calC_n$ is the group generated by $H_j$, $S_j$ for $j\in[n]$ and $\CNOT_{i\to j}$ for $i\neq j\in [n]$, where operators that differ by a global phase are identified, and its elements are called \textit{Clifford operators}.
A \textit{Clifford circuit} is a sequence of the gates $H_j, S_j$ and $\CNOT_{i\to j}$, and the circuit implements the Clifford operator obtained by applying these gates in order.
By Ref.~\cite{Koenig_2014}, the order of the $n$-qubit Clifford group is
\begin{equation}
    |\calC_n|=2^{n^2+2n}\prod_{j=1}^n\qty(4^j-1).
\label{eq:group order}
\end{equation}

A \textit{layer} is one round of gates acting on pairwise disjoint sets of qubits.
A CNOT layer consists of CNOT gates on disjoint pairs of qubits. 
Following Refs.~\cite{Bravyi_2021,Maslov_2018,Maslov_2022}, we assume that single-qubit Clifford gates can be applied anywhere in the circuit at no cost.
The \textit{depth} of a circuit is the smallest number of CNOT layers into which the CNOT gates of the circuit can be arranged without changing the order of the gates on any wire.
The depth $d(U)$ of $U\in\mathcal C_n$ is the minimum number of CNOT layers required to implement $U$.
Since $\CZ_{i,j}=H_j\CNOT_{i\to j}H_j$, a product of CZ gates on disjoint pairs has depth at most one.

A \textit{CNOT circuit} consists only of CNOT gates.
Each CNOT circuit implements an operator $C_A$ acting as $C_A\ket{\xx}=\ket{A\xx}$, where $A\in\GL(n,2)$.
We call $C_A$ the \textit{CNOT circuit} with matrix $A\in\GL(n,2)$, and a \textit{triangular CNOT circuit} if $A\in\mathcal{L}_n$.
Row $i$ of $A$, denoted by $A_{i,*}$, is the \textit{coefficient row} for output wire $i$.
Appending $\CNOT_{i\to j}$ to a CNOT circuit adds the coefficient row of wire $i$ to the coefficient row of wire $j$.
On a computational basis input $\ket{\xx}$, wire $i$ holds the \textit{parity} of the input bits selected by $A_{i,*}$, $\qty(A\xx)_i=A_{i,*}\xx
=\sum_{j\colon A_{ij}=1}x_j \bmod2$.
We have $C_{AB}=C_A C_B$.
Let $d_{\mathrm{CNOT}}(A)$ denote the minimum depth of a CNOT-only circuit for $C_A$.

A \emph{CZ circuit} consists only of CZ gates.
An $n\times n$ matrix $\Gamma=(\gamma_{ij})$ over $\ff$ is \emph{alternating} if $\gamma_{ij}=\gamma_{ji}$ and $\gamma_{ii}=0$ for all $i,j$.
Let $\Alt(n,2)$ denote the set of alternating $n\times n$ matrices over $\ff$.
Each CZ circuit implements an operator $\cz_\Gamma$ acting as
\begin{equation}
 \cz_\Gamma\ket{\xx}=(-1)^{\sum_{i<j}\gamma_{ij}x_ix_j}\ket{\xx},
 \label{eq:cz-circuit}
\end{equation}
where $\Gamma=(\gamma_{ij})\in\Alt(n,2)$.
We call $\cz_\Gamma$ the CZ circuit with matrix $\Gamma$.
We have $\cz_\Gamma=\prod_{i<j}\cz_{i,j}^{\gamma_{ij}}$, and the factors commute.
The \emph{graph state} of $\Gamma$ is $\ket{\psi_\Gamma}=\cz_\Gamma H^{\otimes n}\ket{0^n}$.

A \textit{stabilizer state} is a state $\ket{\psi}=U\ket{0^n}$ with $U\in \calC_n$, and a circuit that implements such an operator $U$ prepares $\ket{\psi}$.
The depth $d(\ket{\psi})$ is the smallest $d(U)$ over the operators $U\in \calC_n$ with $U\ket{0^n}=\ket{\psi}$.
The Pauli operators $P\in\mathcal{P}_n$ with $P\ket{\psi}=\ket{\psi}$ form a group, called the \textit{stabilizer} of $\ket{\psi}$, and \textit{stabilizer generators} of $\ket{\psi}$ are $n$ operators that generate this group and have the form $\pm P_1\otimes\cdots\otimes P_n$ with $P_j\in\{I,X,Y,Z\}$.

The worst-case depths of the four classes are given by
\begin{align}
    D_{\mathrm{CZ}}(n)&\coloneqq \max_{\Gamma\in\Alt(n,2)} d(\CZ_{\Gamma}),\\
    D_{\mathrm{stab}}(n)&\coloneqq \max_{U\in\calC_n} d(U\ket{0^n}),\\
    D_{\mathrm{CNOT}}(n)&\coloneqq \max_{A\in \GL(n,2)} d_{\CNOT}(A),\\
    D_{\mathrm{Cl}}(n)&\coloneqq \max_{U\in\calC_n} d(U).
\end{align}

\section{Main result and proof overview}
\label{sec:main result}
Our main result is the following theorem, which we prove in Sec.~\ref{sec:worst-case-depths}.
The theorem determines the leading constants of the worst-case depths of the four classes and gives a randomized algorithm that finds circuits of at most these depths in expected polynomial time.
\begin{restatable}{theorem}{mainresult}
\label{thm:main}
As $n\to\infty$, the worst-case depths satisfy
\begin{align*}
D_{\mathrm{Cl}}(n)&=\frac{4n}{\log_2 n}\Bigl(1+O\Bigl(\frac{\log_2\log_2 n}{\log_2 n}\Bigr)\Bigr),&D_{\mathrm{CNOT}}(n)&=\frac{2n}{\log_2 n}\Bigl(1+O\Bigl(\frac{\log_2\log_2 n}{\log_2 n}\Bigr)\Bigr),\\
D_{\mathrm{CZ}}(n)&=\frac{n}{\log_2 n}\Bigl(1+O\Bigl(\frac{\log_2\log_2 n}{\log_2 n}\Bigr)\Bigr),&D_{\mathrm{stab}}(n)&=\frac{n}{\log_2 n}\Bigl(1+O\Bigl(\frac{\log_2\log_2 n}{\log_2 n}\Bigr)\Bigr).
\end{align*}
Moreover, a randomized algorithm takes as input a Clifford operator $U\in\calC_n$, a matrix $A\in\GL(n,2)$, a matrix $\Gamma\in\Alt(n,2)$, or an $n$-qubit stabilizer state $\ket{\psi}$.
The operator $U$ is specified by the $2n$ operators $UX_jU^{-1}$ and $UZ_jU^{-1}$ for $j\in[n]$, and the state $\ket{\psi}$ by stabilizer generators of $\ket{\psi}$.
In expected time polynomial in $n$, the algorithm returns a circuit that implements $U$, a CNOT circuit that implements $C_A$, a circuit that implements $\CZ_\Gamma$, or a circuit that prepares $\ket{\psi}$, respectively.
The depth of every returned circuit is at most the right-hand side of the corresponding equality above.
\end{restatable}

The lower bounds for the four classes follow from a counting argument in Sec.~\ref{sec:worst-case-depths}.
To see what an upper bound with leading constant $4$ requires, we consider the canonical form of Ref.~\cite{Bravyi_2021}.
For $\mathbf{h}=(h_1,\ldots,h_n)\in\ff^n$, let $H(\mathbf{h})\coloneqq \prod_{i=1}^n H_i^{h_i}$ and $S(\mathbf{h})\coloneqq \prod_{i=1}^n S_i^{h_i}$.
The operators $H(\mathbf{h})$ and $S(\mathbf{h})$ apply a Hadamard gate and a phase gate, respectively, on each qubit $i$ with $h_i=1$.
We restate Ref.~\cite[Theorem~1]{Bravyi_2021} as the next lemma.

\begin{lemma}[Canonical form~\cite{Bravyi_2021}]
\label{lem:canonical-form}
Let $U\in\calC_n$.
Then there are a vector $\mathbf{h}\in\ff^n$, a permutation matrix $Q\in\GL(n,2)$, and, for $\nu\in\{1,2\}$, a Pauli operator $O_\nu\in\mathcal{P}_n$, a vector $\mathbf{p}_\nu\in\ff^n$, and matrices $\Delta_\nu\in\calL_n$ and $\Gamma_\nu\in\Alt(n,2)$ such that the operators $F_\nu\coloneqq O_\nu C_{\Delta_\nu}\CZ_{\Gamma_\nu}S(\mathbf{p}_\nu)$ satisfy
\begin{equation}
    U=F_1 H(\mathbf{h})C_{Q}F_2.
    \label{eq:canonical-form}
\end{equation}
Moreover, $\mathbf{h}$, $Q$, $O_\nu$, $\mathbf{p}_\nu$, $\Delta_\nu$, and $\Gamma_\nu$ can be computed from the $2n$ operators $UX_jU^{-1}$ and $UZ_jU^{-1}$ for $j\in[n]$ in time polynomial in $n$.
\end{lemma}
We omit the conditions of Ref.~\cite[Theorem~1]{Bravyi_2021} that make this decomposition unique, since our construction does not need uniqueness.
For a permutation $\pi$ of $[n]$ with $Q\ee_i=\ee_{\pi(i)}$, the CNOT circuit $C_Q$ moves the bit on wire $i$ to wire $\pi(i)$, since $C_Q\ket{\xx}=\ket{Q\xx}$.
The operators $O_\nu$, $S(\mathbf{p}_\nu)$, and $H(\mathbf{h})$ are products of single-qubit Clifford gates.
As a result, Lemma~\ref{lem:canonical-form} gives

\begin{equation}
 d(U)\le
 \underbrace{d_{\mathrm{CNOT}}(\Delta_1)+d(\cz_{\Gamma_1})}_{\text{from }F_1}
 +\underbrace{d_{\mathrm{CNOT}}(\Delta_2)+d(\cz_{\Gamma_2})}_{\text{from }F_2}
 +6 .
 \label{eq:canonical-depth}
\end{equation}
The last term accounts for $C_Q$.
Every permutation of the qubits is a product of two layers of disjoint SWAP gates, and each SWAP gate is a product of three CNOT gates~\cite{Moore_2001}.
By Eq.~\eqref{eq:canonical-depth}, if every triangular CNOT circuit and every CZ circuit on $n$ qubits has depth at most $(1+o(1))n/\log_2 n$, then $d(U)\le(4+o(1))n/\log_2 n$ for every $U\in\calC_n$.
For stabilizer-state preparation, every stabilizer state is a graph state up to single-qubit Clifford gates, and thus a single CZ circuit suffices~\cite{Van_den_Nest_2004}.

To bound the depth of the triangular CNOT circuits and the CZ circuits in Eq.~\eqref{eq:canonical-depth}, we split these circuits recursively into register additions, which we define next.
\begin{definition}[Register addition]
\label{def:register addition}
    Let $s,t\geq 1$ and $K\in\ff^{t\times s}$, which we call the \textit{addition matrix}.
    On an $s$-qubit \textit{source register} with basis label $\xx\in\ff^s$ and a disjoint $t$-qubit \textit{target register} with basis label $\yy\in\ff^t$, the \textit{register addition} $C_{T(K)}$ is the unitary operator that acts on each computational basis state as  
    \begin{equation}
    \label{eq:register addition}
    C_{T(K)}\ket{\xx,\yy}=\ket{\xx,\yy+K\xx}\quad \text{with}\quad T(K)=\begin{bmatrix}I_s&0\\ K& I_t\end{bmatrix}.
\end{equation}
Here $\ket{\xx,\yy}\coloneqq \ket{\xx}\otimes \ket{\yy}$ and $I_s, I_t$ are the identity matrices of sizes $s,t$.
\end{definition}
We call the $i$-th wire of the source register \textit{source wire} $i\in[s]$ and the $j$-th wire of the target register \textit{target wire} $j\in[t]$.
In the order of $\ket{\xx,\yy}$, source wire $i$ is qubit $i$ and target wire $j$ is qubit $s+j$, so the CNOT gate from source wire $i$ to target wire $j$ is $\CNOT_{i\to s+j}$.
This operator appears in Refs.~\cite{Brugiere_2021,Jiang_2020,li_2026,Maslov_2022}.

We show that a triangular CNOT circuit and a CZ circuit reduce to register additions.
We first suppose that $n=2m$ and use the first $m$ qubits as the source register and the last $m$ qubits as the target register.
We treat odd $n$ in the proof of Proposition~\ref{prop:triangular-cz}.
Fix $\nu\in\{1,2\}$ and take $L=\Delta_\nu\in\mathcal{L}_n$ from a triangular CNOT circuit and $\Gamma=\Gamma_\nu\in\Alt(n,2)$ from a CZ circuit in the canonical form of Eq.~\eqref{eq:canonical-form}.
Splitting each matrix after row $m$ and column $m$ gives
\begin{equation}
    L=\begin{bmatrix}L_{11}&0\\ L_{21}& L_{22}\end{bmatrix},\qquad\Gamma=\begin{bmatrix}\Gamma_{11}&\Gamma_{21}^\top\\ \Gamma_{21}& \Gamma_{22}\end{bmatrix},
\end{equation}
where $L_{11}, L_{22}\in\calL_m$, $\Gamma_{11},\Gamma_{22}\in\Alt(m,2)$, and $L_{21},\Gamma_{21}\in\ff^{m\times m}$.

For $C_L$, the diagonal submatrices $L_{11}$ and $L_{22}$ are lower triangular with ones on the diagonal.
Perform the circuits for $C_{L_{11}}$ and $C_{L_{22}}$ in parallel on the source and target registers, respectively, then apply the register addition $C_{T(K)}$ with addition matrix $K=L_{21}L^{-1}_{11}$.
These two steps give
\begin{equation}
    \ket{\xx,\yy}\longmapsto \ket{L_{11}\xx,L_{22}\yy}\longmapsto\ket{L_{11}\xx,L_{22}\yy+KL_{11}\xx}=\ket{L_{11}\xx,L_{22}\yy+L_{21}\xx}.
\end{equation}

\begin{figure}
\centering
\includegraphics[width=\linewidth]{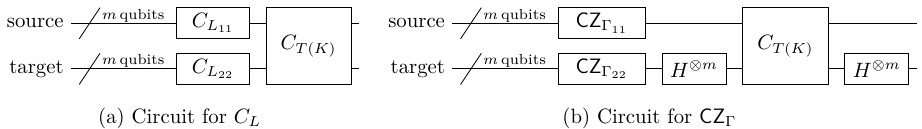}
\caption{One recursive split for $n=2m$. Each slashed line represents a register, each consisting of $m$ qubits. In (a) the addition matrix is $K=L_{21}L_{11}^{-1}$. 
In (b) the addition matrix is $K=\Gamma_{21}$, with Hadamards on the target before and after the addition.}
\label{fig:recursive-circuits}
\end{figure}

For $\CZ_\Gamma$, the diagonal submatrices $\Gamma_{11}$ and $\Gamma_{22}$ specify the CZ gates within the source and target registers, respectively.
The circuits for $\CZ_{\Gamma_{11}}$ and $\CZ_{\Gamma_{22}}$ act on disjoint registers and can run in parallel.
An entry $\qty(\Gamma_{21})_{ji}=1$ specifies the gate $\CZ_{i,m+j}$ between the $i$-th source wire and the $j$-th target wire.
For the string $0^m1^m$ of $m$ zeros followed by $m$ ones, we have $H(0^m 1^m)=I_{2^m}\otimes H^{\otimes m}$.
The gates between registers form the register addition $C_{T(\Gamma_{21})}$ conjugated by $H(0^m1^m)$,
\begin{equation}
\prod_{(\Gamma_{21})_{ji}=1}\CZ_{i,m+j}=H(0^m1^m)C_{T(\Gamma_{21})}H(0^m1^m).
\end{equation}
Figure~\ref{fig:recursive-circuits} shows the resulting circuits for $C_L, \CZ_\Gamma$.

We repeat the split on the diagonal submatrices until each register has one qubit.
All register additions at a given level act on disjoint registers, so only the largest of their depths contributes at that level.
The register sizes are about $n/2,n/4,n/8,\ldots$ at successive levels.
If every register addition with larger register size $m$ has depth at most $(1+o(1))m/\log_2m$, then each of the four circuits in Eq.~\eqref{eq:canonical-depth} has depth at most $(1+o(1))n/\log_2n$.
In Sec.~\ref{sec:synthesis of a register addition}, we prove this depth bound for register additions.

\section{Synthesis of a register addition}
\label{sec:synthesis of a register addition}
In this section, we show that the register addition of Definition~\ref{def:register addition}, with addition matrix $K\in\ff^{t\times s}$, $m\coloneqq\max\{s,t\}$, and $|s-t|\leq 1$, can be implemented in depth at most $(1+o(1))m/\log_2 m$.
The leading term $m/\log_2m$ is optimal, which we show by a counting argument in Sec.~\ref{subsec:proof-addition}.

We first describe the straightforward implementation, in which each CNOT gate adds one input bit to one target wire, which has depth at most $m$.
The \textit{direct circuit} applies one CNOT gate from source wire $i$ to target wire $j$ for each nonzero entry $K_{ji}$,
\begin{equation}
    C_{T(K)}=\prod_{\substack{i\in[s],\ j\in[t]\\K_{ji}=1}}\CNOT_{i\to s+j},
\end{equation}
where the gates commute because the controls of these gates are source wires and the targets are target wires.
To arrange these gates in layers, consider the bipartite graph whose vertices are the $s$ source wires and the $t$ target wires and which has an edge between source wire $i$ and target wire $j$ for each $K_{ji}=1$.
A set of these gates forms one CNOT layer when no two of the corresponding edges share a vertex.
The degree of source wire $i$ is the weight of column $i$ of $K$, the number of nonzero entries in the column, and the degree of target wire $j$ is the weight of row $j$.

By K\H{o}nig's edge-coloring theorem, the edges of a bipartite graph of maximum degree $\lambda$ can be colored with $\lambda$ colors so that edges sharing a vertex have different colors~\cite{Konig_1916}, and such a coloring can be found in polynomial time~\cite{Cole_2001,Alon_2003}.
The gates of each color form one CNOT layer.
Since a row has $s$ entries and a column has $t$ entries, the maximum degree of this graph is at most $m=\max\{s,t\}$, and
\begin{equation}
 d_{\mathrm{CNOT}}(T(K))\leq m,
 \label{eq:direct}
\end{equation}
which suffices for small registers.

\begin{figure}[t]
\centering
\subfloat[Direct circuit\label{fig:addition-direct}]{\includegraphics{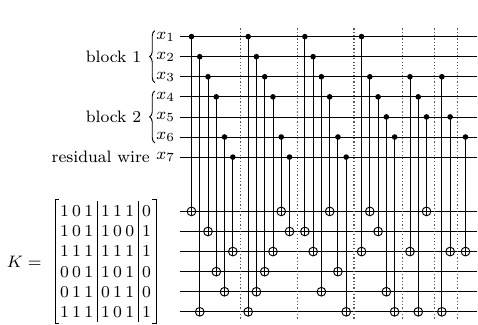}}\hfill
\raisebox{2.49cm}{\tikz\draw[-latex,line width=0.8pt] (0,0) -- (0.5,0);}\hfill
\subfloat[Staged circuit (our construction)\label{fig:addition-ours}]{\includegraphics{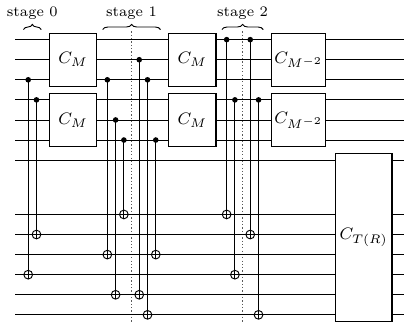}}
\caption{Two circuits for the register addition $C_{T(K)}$ with $s=7$ and $t=6$.
The upper $7$ wires are the source wires, and source wire $i$ holds the bit $x_i$ of the source basis label $\xx$.
The lower $6$ wires are the target wires.
In (a), the matrix to the left of the target wires is the addition matrix $K$, with row $j$ next to target wire $j$, and the vertical lines in $K$ separate two blocks of $c=3$ source wires and one residual wire (see Sec.~\ref{subsec:blocks}).
(a) The direct circuit has one CNOT gate for each nonzero entry of $K$, and an edge coloring arranges these gates in the $7$ CNOT layers separated by the dotted lines.
(b) The staged circuit of Lemma~\ref{lem:finite}.
In each stage, every wire of a block holds the parity of some input bits of the block, and one CNOT gate adds such a parity to each target wire that needs the parity.
Within each stage, an edge coloring arranges these gates in the CNOT layers separated by the dotted lines (see Sec.~\ref{subsec:schedule}).
Here $C_M$ changes the basis of every block between stages, $C_{M^{-2}}$ restores the blocks after the last stage, and $C_{T(R)}$ adds to each target wire $j$ the term $K_{j7}x_7$ of the residual wire, which the stages skip (see Sec.~\ref{subsec:schedule}).
The stages add $K_{\mathrm{blk}}+E$ instead of the columns $K_{\mathrm{blk}}$ of the blocks, where a random shift $E$ of low rank is chosen so that every stage has few CNOT layers (see Sec.~\ref{subsec:shift}).
The remaining matrix $R$ consists of $E$ and the residual columns of $K$ and has low rank, and $C_{T(R)}$ adds $R$ in small depth (see Sec.~\ref{subsec:rank}).
}
\label{fig:addition-overview}
\end{figure}

We reduce this depth by first preparing the parity of several input bits on one source wire and then adding the parity to a target wire with a single CNOT gate.
Reference~\cite{Jiang_2020} implements the register addition in depth $O(m/\log m)$ by grouping the source wires into blocks of $c$ wires.
From each block, a target wire needs the parity of the input bits of the block selected by the corresponding row of the addition matrix $K$, and once a wire of the block holds this parity, one CNOT gate adds the parity to the target wire.
If every target wire needs a nonzero parity from every block, this approach uses about $m^2/c$ such CNOT gates, one per target wire and block.
Using at most about $m$ of these gates per layer, the depth is at least about $m/c$, and a circuit of depth close to $m/c$ must place a CNOT gate on nearly every target wire in nearly every layer.
Reference~\cite{Jiang_2020} lets every wire of a block hold a sequence of parities that includes the parity for each of the $2^c-1$ nonzero coefficient rows and implements $K$ as the sum of two matrices, each of which uses this sequence once.
Our construction instead proceeds in stages.
During a stage, every wire of every block holds the parity for one fixed coefficient row, and we assign each nonzero coefficient row to one wire at one stage.
Since a CNOT circuit on a block can make the $c$ wires hold the parities for any $c$ linearly independent coefficient rows, the wires of the blocks hold the parities for one set of $c$ such rows per stage, and Lemma~\ref{lem:cover} shows that about $2^c/c$ such sets cover all nonzero coefficient rows.
Instead of the second use of the sequence of parities of Ref.~\cite{Jiang_2020}, we add a random shift of low rank to $K$ so that in each stage at most about $m/2^c$ CNOT gates act on any wire.
Since the shift has low rank, a CNOT circuit of depth $O(c\log m)$ removes the shift after the stages.
The depth is thus about $(2^c/c)(m/2^c)=m/c$, and $c$ slightly smaller than $\log_2 m$ gives $(1+o(1))m/\log_2 m$.
In the rest of this section, we make the outline above rigorous and state and prove the resulting depth bound as Theorem~\ref{thm:addition} in Sec.~\ref{subsec:proof-addition}.
Figure~\ref{fig:addition-overview} compares the direct circuit with the circuit outlined above, which we call the \textit{staged circuit}.

\subsection{Adding parities of source wires with single CNOT gates}
\label{subsec:blocks}
By Definition~\ref{def:register addition}, on an input with source basis label $\xx\in\ff^s$, the register addition adds the bit $\qty(K\xx)_j=\sum_{i\in[s]}K_{ji}x_i$ to target wire $j$.
To add this bit with few CNOT gates, we group the first $rc$ source wires into $r=\lfloor s/c\rfloor$ blocks of $c$ consecutive wires, where the block width $c\in[s]$ is chosen in Sec.~\ref{subsec:proof-addition}.
For $k\in[r]$, \textit{block} $k$ consists of the source wires with indices in $\mathcal I_k=\{(k-1)c+1,\ldots,kc\}$, and wire $(k,a)$ is wire $a$ of block $k$, i.e., wire $(k-1)c+a$.
The remaining $s-rc$ source wires are the \textit{residual wires}, which are treated separately in Secs.~\ref{subsec:schedule} and \ref{subsec:rank}.
Accordingly, we split $K=[K_{\mathrm{blk}}\mid K_{\mathrm{res}}]$ into the first $rc$ columns and the residual columns.
The \textit{sub-row} $K_{j,\calI_k}\in\ff^{1\times c}$ is the part of row $j$ of $K$ in the columns $\calI_k$.
Let $\xx_{\calI_k}\coloneqq \qty(x_{(k-1)c+1},\ldots,x_{kc})^\top$ denote the input bits of block $k$.
The bit $(K\xx)_j$ is given by the sum of one partial sum for each block and the terms contributed by the residual wires, i.e.,
\begin{equation}
 \label{eq:block-sum}
    (K\xx)_j=\sum_{k=1}^r K_{j,\calI_k }\xx_{\calI_k}+\sum_{i=rc+1}^sK_{ji}x_i,
\end{equation}
where $K_{j,\calI_k}\xx_{\calI_k}=\sum_{i\in\calI_k\colon K_{ji}=1}x_i$.
The partial sum for block $k$ is the parity of the input bits selected by the sub-row $K_{j,\calI_k}$.

In the direct circuit, the partial sum $K_{j,\calI_k}\xx_{\calI_k}$ in Eq.~\eqref{eq:block-sum} takes one CNOT gate for each one in the sub-row $K_{j,\calI_k}$, i.e., up to $c$ CNOT gates.
We replace these CNOT gates by a single CNOT gate from a wire of block $k$ that holds this parity.
To prepare this parity on a wire of block $k$, we apply a CNOT circuit $C_X$ with $X\in\GL(c,2)$ to the $c$ wires of the block.
The basis label of the block changes from $\xx_{\calI_k}$ to $X\xx_{\calI_k}$, and wire $(k,a)$ holds the parity $X_{a,*}\xx_{\calI_k}$ with coefficient row $X_{a,*}$.
If $X_{a,*}=K_{j,\calI_k}$, one CNOT gate from wire $(k,a)$ to target wire $j$ adds the whole partial sum.
Since a CNOT gate leaves the bit on its control wire unchanged, the parities prepared by one application of $C_X$ can be added to any number of target wires.

Since $K$ is arbitrary, a sub-row $K_{j,\calI_k}$ may be any of the $q-1$ nonzero rows in $\ff^{1\times c}$, where $q=2^c$.
However, the $c$ wires of block $k$ hold only $c$ parities at a time, with the coefficient rows $X_{1,*},\ldots,X_{c,*}$.
Since $X$ is invertible, these $c$ rows are linearly independent and form a basis of $\ff^{1\times c}$, and we say that the block holds this basis.
Therefore, we let all blocks hold the same sequence of bases, and a \textit{stage} is the period during which the blocks hold one basis.
During a stage, CNOT gates from the wires of the blocks add the parities held by these wires to target wires.
For the same sequence to be used for every $K$, every nonzero row must appear as a coefficient row on some wire at some stage.
Between consecutive stages, CNOT gates within every block change the basis in extra CNOT layers, and therefore we want the smallest possible number of stages.
Since each stage provides $c$ coefficient rows, at least $\sigma\coloneqq\lceil(q-1)/c\rceil$ stages are needed.
The next lemma attains this minimum $\sigma$ with the matrices $I_c,M,\ldots,M^{\sigma-1}$ for stages $0,1,\ldots,\sigma-1$, so every change of basis applies the same CNOT circuit $C_M$ to all blocks in parallel.

\begin{lemma}[Basis cover]
\label{lem:cover}
Let $c\ge1$, $q=2^c$, and $\sigma=\lceil(q-1)/c\rceil$.
There is an $M\in\GL(c,2)$ such that every nonzero $\zz\in\ff^{1\times c}$ is a row of $M^\tau$ for some $\tau\in\{0,\ldots,\sigma-1\}$.
Moreover, $M$ and, for every nonzero $\zz$, a stage $\tau(\zz)\in\{0,\ldots,\sigma-1\}$ and a \emph{position} $a(\zz)\in[c]$ with $(M^{\tau(\zz)})_{a(\zz),*}=\zz$ can be computed in time polynomial in $q$.
\end{lemma}
\begin{proof}
Let $f$ be a polynomial of degree $c$ with coefficients in $\ff$.
For a polynomial $g$ with coefficients in $\ff$, let $g\bmod f$ denote the remainder of $g$ on division by $f$, and identify $g\bmod f=z_1+z_2x+\cdots+z_cx^{c-1}$ with the row vector $\zz=\qty(z_1,\ldots,z_c)\in\ff^{1\times c}$.
We call $f$ primitive if $x^0\bmod f,\ldots,x^{q-2}\bmod f$ are the $q-1$ nonzero row vectors, each appearing once, and $x^{q-1}\bmod f=1$.
Such an $f$ exists for every $c\ge1$~\cite[Ch.~3]{Lidl_1996}.

Fix a primitive $f$, and let $M\in\ff^{c\times c}$ be the matrix whose row $a$ is $x^{c+a-1}\bmod f$ for $a\in[c]$.
By linearity of the remainder, $(g\bmod f)M=x^cg\bmod f$ for every polynomial $g$.
Row $a$ of $I_c$ is $x^{a-1}\bmod f$, so applying this identity $\tau$ times shows that row $a$ of $M^\tau$ is $x^{c\tau+a-1}\bmod f$.
Since $x^{q-1}\bmod f=1$, multiplying a polynomial by $x^{q-1}$ does not change its remainder, so row $a$ of $M^{q-1}$ is $x^{a-1}\bmod f$, and hence $M^{q-1}=I_c$ and $M$ is invertible.
The rows of $I_c,M,\ldots,M^{\sigma-1}$ are $x^0\bmod f,\ldots,x^{\sigma c-1}\bmod f$, which include all nonzero row vectors because $\sigma c\ge q-1$.
More precisely, each nonzero $\zz$ equals $x^{c\tau+a-1}\bmod f$ for a unique pair of $\tau\in\{0,\ldots,\sigma-1\}$ and $a\in[c]$ with $c\tau+a\le q-1$, and we set $\tau(\zz)=\tau$ and $a(\zz)=a$.

To find a primitive $f$, we check the definition for each of the $2^c$ polynomials of degree $c$.
The check starts from $x^0\bmod f=1$ and computes each of $x^1\bmod f,\ldots,x^{q-1}\bmod f$ from the preceding remainder by multiplying by $x$ and taking the remainder.
For a primitive $f$, this list also gives $M$ and the pair $(\tau(\zz),a(\zz))$ of every nonzero $\zz$, so the computation takes time polynomial in $q$.
\end{proof}

Lemma~\ref{lem:cover} assigns to each nonzero row $\zz$ a stage $\tau(\zz)$ and a position $a(\zz)$ within a block.
In Secs.~\ref{subsec:blocks} to~\ref{subsec:rank}, the block width $c$ is fixed, which also fixes $r$, $q$, $\sigma$, $K_{\mathrm{blk}}$, and $K_{\mathrm{res}}$.

We use the matrix $M$, the stages $\tau(\zz)$, and the positions $a(\zz)$ from the proof of Lemma~\ref{lem:cover}, where row $a$ of $M$ is $x^{c+a-1}\bmod f$ for a primitive $f$ of degree $c$.
If $\sigma c>q-1$, the last $\sigma c-(q-1)$ rows of $M^{\sigma-1}$ repeat rows of $I_c$, and stage $\sigma-1$ has no CNOT gate from the wires with these coefficient rows to target wires, since the proof assigns each of these rows to stage $0$.

By Lemma~\ref{lem:cover}, every nonzero sub-row $\zz=K_{j,\calI_k}$ has a stage $\tau(\zz)$ at which wire $(k,a(\zz))$ holds the parity $\zz\xx_{\calI_k}$, so one CNOT gate at that stage adds this partial sum to target wire $j$.
Doing so for all $j$ and $k$ during the $\sigma$ stages adds the first sum in Eq.~\eqref{eq:block-sum} to every target wire $j$ with one CNOT gate per nonzero sub-row.
However, the lemma does not bound the number of layers in a stage.
CNOT gates that share a wire need different layers, and for an arbitrary $K$, many target wires may need the same source wire, or one target wire may need parities from many blocks, at the same stage.

\subsection{Decomposing the addition into stages}
\label{subsec:schedule}
We now describe the circuit for all stages through addition matrices.
By Sec.~\ref{subsec:blocks}, at stage $\tau\in\{0,\ldots,\sigma-1\}$, the basis label of each block $k\in[r]$ is $M^\tau\xx_{\calI_k}$.
On the whole source register, the basis label at stage $\tau$ is $\widehat M^\tau\xx$, where $\widehat M\coloneqq M\oplus\cdots\oplus M\oplus I_{s-rc}\in\GL(s,2)$ applies $M$ to each of the $r$ blocks and leaves the residual wires unchanged.
The CNOT gates from source wires to target wires in stage $\tau$ implement the register addition $C_{T(K_\tau)}$ on the basis label $\widehat M^\tau\xx$, and stage $\tau$ adds $K_\tau\widehat M^\tau\xx$ to the target basis label.
After the last stage, we restore the source basis label to $\xx$ and apply a register addition with addition matrix $R\in\ff^{t\times s}$, which adds $R\xx$.
The whole circuit therefore implements $C_{T(K)}$ when
\begin{equation}
    K=\sum_{\tau=0}^{\sigma-1}K_\tau\widehat{M}^\tau+R.
     \label{eq:stage-decomposition}
\end{equation}
By the argument for Eq.~\eqref{eq:direct}, the number of CNOT layers of stage $\tau$ equals the largest row or column weight of $K_\tau$, and Lemma~\ref{lem:rectangle} adds $R\xx$ in at most $(2\lceil\log_2 m\rceil+1)\operatorname{rank}R$ layers.
Therefore, we need a decomposition~\eqref{eq:stage-decomposition} in which every $K_\tau$ has small row and column weights and $R$ has low rank.

The stages described at the end of Sec.~\ref{subsec:blocks} have one CNOT gate for each nonzero sub-row of $K_{\mathrm{blk}}$ and add $[K_{\mathrm{blk}}\mid 0]\xx$ to the target basis label, but the matrices $K_\tau$ of these stages can have large row and column weights.
To reduce these weights, we let the stages add $[B\mid 0]\xx$ instead of $[K_{\mathrm{blk}}\mid 0]\xx$ for
\begin{equation}
 B=K_{\mathrm{blk}}+E,
 \label{eq:shifted}
\end{equation}
where $E$ is a random matrix of low rank specified in Sec.~\ref{subsec:shift}.

In the stages of Sec.~\ref{subsec:blocks}, the gates on the source register do not depend on $K_{\mathrm{blk}}$, and only the CNOT gates between the registers do.
For a matrix $B\in\ff^{t\times rc}$ with the sub-rows $\bb_{jk}\coloneqq B_{j,\calI_k}$, we define the \emph{stages for $B$} in the same way with $B$ instead of $K_{\mathrm{blk}}$.
The gates on the source register are unchanged, and the only CNOT gates between the registers are one gate from wire $(k,a(\bb_{jk}))$ to target wire $j$ at stage $\tau(\bb_{jk})$ for each pair $(j,k)$ with $\bb_{jk}\ne\zero$.
By Lemma~\ref{lem:cover}, the CNOT gate for $(j,k)$ adds the partial sum $\bb_{jk}\xx_{\calI_k}$ to target wire $j$, so the stages for $B$ add $[B\mid 0]\xx$.
Since stage $\tau$ adds $K_\tau\widehat M^\tau\xx$ for every input $\xx$, the matrices $K_\tau$ of the stages for $B$ satisfy $\sum_\tau K_\tau\widehat M^\tau=[B\mid 0]$, and Eq.~\eqref{eq:stage-decomposition} holds with
\begin{equation}
 R=K+[B\mid 0].
 \label{eq:remainder}
\end{equation}

For $B$ in Eq.~\eqref{eq:shifted}, the matrix $R=[E\mid K_{\mathrm{res}}]$ has low rank because $E$ has low rank and $K_{\mathrm{res}}$ has $s-rc<c$ columns, and it remains to bound the row and column weights of the matrices $K_\tau$ of the stages for $B$.
As in the argument for Eq.~\eqref{eq:direct}, these weights are the degrees of the target and source wires in stage $\tau$.
The degree of a wire of block $k$ is the number of target wires that need the parity held by this wire, and the degree of target wire $j$ is the number of blocks that send parities to target wire $j$ in stage $\tau$.
We bound the degrees by the following conditions on the sub-rows of $B$.

\begin{definition}[Degree bounds]
\label{def:balanced}
Let $\lambda$ be a positive integer.
We say that a matrix $B\in\ff^{t\times rc}$ satisfies the degree bounds with parameter $\lambda$ if the sub-rows $\bb_{jk}$ of $B$ satisfy the following two conditions.
\begin{enumerate}
\item For every block $k\in[r]$ and every nonzero $\zz\in\ff^{1\times c}$, at most $\lambda$ indices $j\in[t]$ satisfy $\bb_{jk}=\zz$.
\item For every $j\in[t]$ and every $\tau\in\{0,\ldots,\sigma-1\}$, at most $\lambda$ blocks $k\in[r]$ satisfy $\bb_{jk}\ne\zero$ and $\tau(\bb_{jk})=\tau$.
\end{enumerate}
\end{definition}

The next lemma uses this bound to count the CNOT layers of the stages for $B$, including the layers that change and restore the bases.

\begin{lemma}[Depth of the stages]
\label{lem:schedule}
If $B\in\ff^{t\times rc}$ satisfies the degree bounds with parameter $\lambda$, then $d_{\mathrm{CNOT}}(T(B))\le\sigma\lambda+\sigma c^2$.
Moreover, the stages for $B$ form a CNOT circuit with at most this depth, which can be computed in time polynomial in $t$, $rc$, and $q$.
\end{lemma}
\begin{proof}
    The stages for $B$ form a CNOT circuit that implements $C_{T(B)}$ on the $rc$ wires of the blocks and the $t$ target wires.
    We count the CNOT layers of this circuit in two parts.
    At each stage $\tau$, the CNOT gates from source wires to target wires implement $C_{T(K_\tau)}$.
    By the choice of these gates, the nonzero entries of the column of $K_\tau$ for wire $(k,a)$ lie in the rows $j$ with $\bb_{jk}\ne\zero$ and $(\tau(\bb_{jk}),a(\bb_{jk}))=(\tau,a)$.
    By Lemma~\ref{lem:cover}, these $\bb_{jk}$ all equal $(M^\tau)_{a,*}$, so condition~1 bounds the weight of this column by $\lambda$.
    The weight of row $j$ of $K_\tau$ is the number of blocks $k$ with $\bb_{jk}\ne\zero$ and $\tau(\bb_{jk})=\tau$, which is at most $\lambda$ by condition~2.
    The edge coloring in the argument for Eq.~\eqref{eq:direct}, applied to $K_\tau$, arranges these gates in at most $\lambda$ layers.
    Thus, the $\sigma$ stages take at most $\sigma\lambda$ layers.

    On the source register, the circuit applies $C_M$ to every block for each of the $\sigma-1$ changes of basis between consecutive stages, and $C_{M^{1-\sigma}}$ to every block for the restoration of the source basis label after the last stage.
    The depth of each of these $\sigma$ circuits equals the depth of a CNOT circuit implementing $C_M$ or $C_{M^{1-\sigma}}$ on the $c$ wires of one block.

    Both $M$ and $M^{1-\sigma}$ belong to $\GL(c,2)$.
    Gaussian elimination reduces every matrix in $\GL(c,2)$ to $I_c$ by at most $c^2$ additions of one row to another row, since each column needs at most one addition to make the diagonal entry one and at most $c-1$ additions to clear the other entries.
    Adding row $i$ to row $j$ corresponds to the gate $\cx_{i\to j}$, and each addition is self-inverse, so $C_M$ and $C_{M^{1-\sigma}}$ each have a CNOT circuit with at most $c^2$ gates~\cite{Patel_2008}.
    
    Thus, the gates on the source register take at most $\sigma c^2$ layers, and the total depth is at most $\sigma\lambda+\sigma c^2$.
    Finally, computing $M$, $\tau(\cdot)$, and $a(\cdot)$ takes time polynomial in $q$ by Lemma~\ref{lem:cover}, and the edge coloring of each of the $\sigma$ stages takes time polynomial in $t$ and $rc$~\cite{Cole_2001,Alon_2003}.
    Gaussian elimination gives CNOT circuits for $C_M$ and $C_{M^{1-\sigma}}$ in time polynomial in $q$.
\end{proof}

\subsection{Satisfying the degree bounds by a random low-rank matrix}
\label{subsec:shift}
It remains to choose $E$ of low rank such that $B$ in Eq.~\eqref{eq:shifted} satisfies the degree bounds with a small $\lambda$.
We take $E$ at random of the following form.

\begin{definition}[Shift matrix]
\label{def:shift}
For row vectors $\uu_1,\ldots,\uu_t,\vv_1,\ldots,\vv_r\in\ff^{1\times c}$, the shift matrix of these vectors is the matrix $E\in\ff^{t\times rc}$ whose sub-rows are $E_{j,\calI_k}=\uu_j+\vv_k$ for all $j\in[t]$ and $k\in[r]$.
We call $\uu_1,\ldots,\uu_t$ the row shifts and $\vv_1,\ldots,\vv_r$ the block shifts.
\end{definition}

Every shift matrix $E$ is the sum of the matrix with row $j$ equal to $(\uu_j,\ldots,\uu_j)\in\ff^{1\times rc}$ and the matrix with every row equal to $(\vv_1,\ldots,\vv_r)$.
Hence $E$ has rank at most $c+1$, and 
\begin{equation}
\operatorname{rank}R\leq c+1+s-rc.
\label{eq:rankR-bound}
\end{equation}
The sub-rows of $B$ in Eq.~\eqref{eq:shifted} are $\bb_{jk}=K_{j,\calI_k}+\uu_j+\vv_k$.
Choose all $c(t+r)$ entries of the shifts $\uu_1,\ldots,\uu_t,\vv_1,\ldots,\vv_r$ independently and uniformly from $\ff$.
For these shifts, the number of indices in condition 1 and the number of blocks in condition 2 of Definition~\ref{def:balanced} have means at most $\max\{t,rc\}/q$, which is at most $m/q$.
Small means alone do not suffice, because condition~1 must hold for every block $k$ and every nonzero $\zz$ and condition~2 for every $j\in[t]$ and every stage $\tau$.
The next lemma bounds the probability that $B$ violates the degree bounds with an integer $\lambda\ge(1+\varepsilon)\mu$ for $\mu\ge\max\{t,rc\}/q$ and $\varepsilon\in(0,1]$.

\begin{lemma}[Choice of the shift]
\label{lem:shift}
Let $\mu\ge\max\{t,rc\}/q$ and $0<\varepsilon\le1$, and let $\lambda$ be an integer with $\lambda\ge(1+\varepsilon)\mu$.
Let $\uu_1,\ldots,\uu_t,\vv_1,\ldots,\vv_r$ be independent random vectors, each uniformly distributed on $\ff^{1\times c}$, and let $E$ be the shift matrix of these vectors.
Then the probability that $B=K_{\mathrm{blk}}+E$ does not satisfy the degree bounds of Definition~\ref{def:balanced} with parameter $\lambda$ is at most
\begin{equation}
 \bigl(r(q-1)+t\sigma\bigr)\exp\bigl(-\varepsilon^2\mu/3\bigr).
 \label{eq:failure}
\end{equation}
\end{lemma}

\begin{proof}
The degree bounds require condition~1 for the $r(q-1)$ pairs $(k,\zz)$ of a block $k$ and a nonzero $\zz$, and condition~2 for the $t\sigma$ pairs $(j,\tau)$ of an index $j\in[t]$ and a stage $\tau$.
We show that the condition for each of these pairs fails with probability at most $\exp(-\varepsilon^2\mu/3)$, so the union bound over the $r(q-1)+t\sigma$ pairs gives Eq.~\eqref{eq:failure}.

For a pair $(k,\zz)$ in condition~1, let $D$ be the number of indices $j\in[t]$ with $\bb_{jk}=\zz$.
Given $\vv_k$, each $\bb_{jk}$ depends only on $\uu_j$ and is uniformly distributed, so the events $\bb_{jk}=\zz$ for $j\in[t]$ are independent and each of these events has probability $1/q$.

For a pair $(j,\tau)$ in condition~2, let $D$ be the number of blocks $k\in[r]$ with $\bb_{jk}\ne\zero$ and $\tau(\bb_{jk})=\tau$.
By Lemma~\ref{lem:cover}, every nonzero $\zz$ with $\tau(\zz)=\tau$ is a row of $M^\tau$, so at most $c$ nonzero $\zz$ satisfy $\tau(\zz)=\tau$.
Given $\uu_j$, each $\bb_{jk}$ depends only on $\vv_k$ and is uniformly distributed, so the events that $\bb_{jk}\ne\zero$ and $\tau(\bb_{jk})=\tau$ for $k\in[r]$ are independent, and each of these events has probability at most $c/q$.

Given $\vv_k$ or $\uu_j$, the number $D$ in both cases is the sum of the indicator variables of these events.
These indicator variables are independent and have means adding up to at most $\max\{t,rc\}/q\le\mu$, so the Chernoff bound~\cite[Theorem 1.10.21(a) and Eq.(1.10.5)]{Doerr_2019} gives $\Pr(D\ge(1+\varepsilon)\mu)\le\exp(-\varepsilon^2\mu/3)$.
Since the condition fails exactly when $D>\lambda$ and $\lambda\ge(1+\varepsilon)\mu$, the probability that the condition fails is at most $\exp(-\varepsilon^2\mu/3)$ for every value of $\vv_k$ or $\uu_j$ and hence also without conditioning.
\end{proof}
Note that we do not take $E$ with independent and uniformly distributed entries, since $\operatorname{rank}R$ is then close to $\min\{t,rc\}$ with high probability, where $\min\{t,rc\}\ge m-c$ by $|s-t|\le1$.
In this case, the bound $(2\lceil\log_2 m\rceil+1)\operatorname{rank}R$ of Sec.~\ref{subsec:schedule} exceeds the bound $m$ of Eq.~\eqref{eq:direct} for the direct circuit.
In Sec.~\ref{subsec:proof-addition}, we choose $\mu=m/q$ and $\varepsilon$ so that the bound of Eq.~\eqref{eq:failure} tends to zero and the smallest integer $\lambda\ge(1+\varepsilon)\mu$ is close to $m/q$.

\subsection{Low-rank register additions}
\label{subsec:rank}
After the stages for $B$, we still have to implement the register addition with addition matrix $R=[E\mid K_{\mathrm{res}}]$, which has rank at most $c+1+s-rc$.
Two register additions with addition matrices $K_1,K_2\in\ff^{t\times s}$ add $K_1\xx+K_2\xx$, i.e.,
\begin{equation}
 C_{T(K_1)}C_{T(K_2)}=C_{T(K_1+K_2)}.
 \label{eq:addition-law}
\end{equation}
The matrix $R$ can be decomposed into a sum of $h=\operatorname{rank}R$ matrices of rank one, so by Eq.~\eqref{eq:addition-law} the register addition $C_{T(R)}$ is the product of the $h$ register additions with these matrices as addition matrices.
Each of these addition matrices, as a matrix of rank one, is the product of a nonzero column vector and a nonzero row vector and thus has the form $\one_J\one_I^\top$ for nonempty sets $I\subseteq[s]$ and $J\subseteq[t]$.
On an input with source basis label $\xx$, the register addition $C_{T(\one_J\one_I^\top)}$ adds $\one_J\one_I^\top\xx=\bigl(\sum_{i\in I}x_i\bigr)\one_J$ to the target basis label, i.e., the parity $\sum_{i\in I}x_i$ to every target wire in $J$.
The next lemma implements $C_{T(\one_J\one_I^\top)}$ in depth at most $2\lceil\log_2 m\rceil+1$
by conjugating the circuit of Ref.~\cite[Lemma~1]{Maslov_2022} with Hadamard gates on the wires in $J$,
and hence $C_{T(R)}$ in depth at most $(2\lceil\log_2 m\rceil+1)\operatorname{rank}R$.

\begin{lemma}[Depth of low-rank register additions~\cite{Maslov_2022}]
\label{lem:rectangle}
For nonempty sets $I\subseteq[s]$ and $J\subseteq[t]$,
\begin{equation}
 d_{\mathrm{CNOT}}\bigl(T(\one_J\one_I^\top)\bigr)\le2\max\bigl\{\lceil\log_2|I|\rceil,\lceil\log_2|J|\rceil\bigr\}+1.
 \label{eq:rank-one}
\end{equation}
Moreover, for $m=\max\{s,t\}$, every $R\in\ff^{t\times s}$ of rank $h$ satisfies $d_{\mathrm{CNOT}}(T(R))\leq h(2\lceil\log_2 m\rceil+1)$, and a CNOT circuit that implements $C_{T(R)}$ in depth at most this bound can be computed from $R$ in time polynomial in $m$.
\end{lemma}

\begin{proof}
The CZ gates between every wire in $I$ and every wire in $J$ together multiply $\ket{\xx,\yy}$ by $(-1)^{(\one_I^\top\xx)(\one_J^\top\yy)}$, and the first construction in the proof of Ref.~\cite[Lemma~1]{Maslov_2022} implements these CZ gates in depth $2\max\{\lceil\log_2|I|\rceil,\lceil\log_2|J|\rceil\}+1$.
That construction computes the parities $\one_I^\top\xx$ and $\one_J^\top\yy$ on one wire each with trees of CNOT gates on the wires $I$ and on the wires $J$, respectively, applies one CZ gate between these two wires, and uncomputes the parities.
As in the proof of Ref.~\cite[Proposition~1]{Maslov_2022}, conjugation by Hadamard gates on the wires in $J$ turns every gate of that construction into a CNOT gate and the implemented operator into $C_{T(\one_J\one_I^\top)}$.
The conjugated circuit is a CNOT circuit of the same depth that implements $C_{T(\one_J\one_I^\top)}$, which gives Eq.~\eqref{eq:rank-one}.

Gaussian elimination finds a decomposition of a matrix $R\in\ff^{t\times s}$ of rank $h$ into a sum of $h$ matrices of rank one in time polynomial in $m$.
Each of these matrices has the form $\one_J\one_I^\top$ with $|I|\le s\le m$ and $|J|\le t\le m$, so Eqs.~\eqref{eq:addition-law} and~\eqref{eq:rank-one} give $d_{\mathrm{CNOT}}(T(R))\le h\,(2\lceil\log_2 m\rceil+1)$.
The circuits above for these $h$ matrices take time polynomial in $m$ to construct and implement $C_{T(R)}$ in depth at most this bound.
\end{proof}

The next lemma combines Lemmas~\ref{lem:schedule} and~\ref{lem:rectangle} into one depth bound for the fixed block width $c$.

\begin{lemma}[Depth of the staged circuit]
\label{lem:finite}
Let $\lambda$ be a positive integer, and let $E$ be a shift matrix of Definition~\ref{def:shift} such that $B=K_{\mathrm{blk}}+E$ satisfies the degree bounds of Definition~\ref{def:balanced} with parameter $\lambda$.
Then
\begin{equation}
 d_{\mathrm{CNOT}}(T(K))\le\sigma\lambda+\sigma c^2+(c+1+s-rc)\bigl(2\lceil\log_2 m\rceil+1\bigr).
 \label{eq:finite}
\end{equation}
Moreover, the stages for $B$ followed by the circuit of Lemma~\ref{lem:rectangle} for $R=[E\mid K_{\mathrm{res}}]$ form a CNOT circuit that implements $C_{T(K)}$ and has depth at most the right-hand side of Eq.~\eqref{eq:finite}.
This CNOT circuit can be computed from $K$ and $E$ in time polynomial in $m$ and $q$.
\end{lemma}

\begin{proof}
By Eqs.~\eqref{eq:stage-decomposition} and~\eqref{eq:remainder}, the stages for $B$ followed by the circuit of Lemma~\ref{lem:rectangle} for $R$ implement $C_{T(K)}$.
The stages for $B$ have depth at most $\sigma\lambda+\sigma c^2$ by Lemma~\ref{lem:schedule}, and the circuit for $R$ has depth at most $(c+1+s-rc)(2\lceil\log_2 m\rceil+1)$ by Lemma~\ref{lem:rectangle} and Eq.~\eqref{eq:rankR-bound}.
The staged circuit has depth at most the sum of these two bounds, which is the right-hand side of Eq.~\eqref{eq:finite}.
By Lemmas~\ref{lem:schedule} and~\ref{lem:rectangle}, the stages for $B$ and the circuit for $R$ can be computed from $K$ and $E$ in time polynomial in $m$ and $q$.
\end{proof}

\subsection{Register additions with the optimal leading constant}
\label{subsec:proof-addition}

In this subsection, we fix the parameters of the staged circuit, provide Algorithm~\ref{alg:guaranteed}, and prove Theorem~\ref{thm:addition} on the depth of a register addition.

We choose two parameters, the block width $c$ of Sec.~\ref{subsec:blocks}, and the parameter $\varepsilon$ of Lemma~\ref{lem:shift}, so that the depth bound of Eq.~\eqref{eq:finite} has the leading term $m/\log_2 m$.
For given $s$ and $t$, the other quantities in this bound follow from these two parameters.
Recall from Sec.~\ref{subsec:blocks} that the first $rc$ source wires form $r=\lfloor s/c\rfloor$ blocks of width $c\in[s]$.
By Lemma~\ref{lem:cover}, each of the $q-1$ nonzero coefficient rows of a block, where $q=2^c$, is assigned to one wire of the block at one of $\sigma=\lceil (q-1)/c\rceil$ stages.
If $B=K_{\mathrm{blk}}+E$ satisfies the degree bounds with parameter $\lambda$, the CNOT gates between the registers take at most $\sigma\lambda$ layers, which is the first term of Eq.~\eqref{eq:finite}.
For the random shift matrix $E$ of Lemma~\ref{lem:shift}, the degrees in one stage have means at most $\mu=m/q$, and the lemma applies to every integer $\lambda\ge(1+\varepsilon)\mu$ with $\varepsilon\in(0,1]$.
We take the smallest such $\lambda$, i.e., $\lambda=\lceil (1+\varepsilon)\mu\rceil$, and $\sigma\approx q/c$ then gives $\sigma\lambda\approx(1+\varepsilon)\,m/c$.
Thus, the leading term $m/\log_2 m$ needs (a) $c=(1-o(1))\log_2 m$ and $\varepsilon=o(1)$.

A larger $c$, however, increases the second term $\sigma c^2\approx qc$ of Eq.~\eqref{eq:finite}, which bounds the number of layers for the changes of basis and must satisfy (b) $qc=o(m/c)$.
A larger $c$ also decreases $\mu$, and the bound $\qty(r(q-1)+t\sigma)\exp\qty(-\varepsilon^2\mu/3)$ of Lemma~\ref{lem:shift} on the probability that $B$ violates the degree bounds is less than one only if (c) $\varepsilon^2\mu/3>\ln(m-1)$, since $r(q-1)+t\sigma\ge m-1$.

Using $\ell=\lceil\log_2 m\rceil$, we here provide Algorithm~\ref{alg:guaranteed}, which forms the staged circuit of Secs.~\ref{subsec:blocks} to~\ref{subsec:rank} with the parameters
\begin{equation}
\begin{gathered}
 c=\max\qty{c'\colon c'\text{ is a positive integer satisfying }8\cdot2^{c'}\ell^3\le m},\qquad\varepsilon=\frac1\ell,\\
 q=2^c,\qquad \mu=\frac mq,\qquad \lambda=\lceil(1+\varepsilon)\mu\rceil.
\end{gathered}
\label{eq:parameters}
\end{equation}
We take the largest block width $c$ under the condition $8\cdot2^c\ell^3\le m$, i.e., $\mu\ge8\ell^3$.
This condition gives $\varepsilon^2\mu/3\ge8\ell/3>\ln(m-1)$ and hence constraint (c), and the largest such $c$ equals $\log_2 m-3\log_2\ell-O(1)$.
With $\varepsilon=1/\ell=o(1)$, this $c$ satisfies constraint (a) by $c=(1-o(1))\log_2 m$ and constraint (b) by $qc\le mc/(8\ell^3)=o(m/c)$.
If no positive integer $c'$ satisfies $8\cdot2^{c'}\ell^3\le m$, i.e., if $16\ell^3>m$, the algorithm returns the direct circuit instead.
The algorithm also returns the direct circuit if $m=1$.

\begin{algorithm}[htbp]
\caption{Register addition with the depth bound of Theorem~\ref{thm:addition}}
\label{alg:guaranteed}
\small\begin{algorithmic}[1]
\Require An addition matrix $K\in\ff^{t\times s}$ with positive integers $s,t$ and $|s-t|\le1$.
\Ensure A CNOT circuit implementing $C_{T(K)}$.
\State Set $m=\max\{s,t\}$ and $\ell=\lceil\log_2 m\rceil$.
\If{$m=1$ or $16\ell^3>m$}
  \State \Return the direct circuit, with its gates arranged in layers by an edge coloring.\Comment{Eq.~\eqref{eq:direct}}
\EndIf
\State Set $c$ to the largest positive integer with $8\cdot2^c\ell^3\le m$.\Comment{Eq.~\eqref{eq:parameters}}
\State Set $q=2^c$, $r=\lfloor s/c\rfloor$, $\sigma=\lceil(q-1)/c\rceil$, and $K_{\mathrm{blk}}$ and $K_{\mathrm{res}}$ to the first $rc$ columns and the other $s-rc$ columns of $K$.\Comment{Sec.~\ref{subsec:blocks}}
\State Set $\lambda=\lceil(1+1/\ell)\,m/q\rceil$.
\State Find a primitive polynomial $f$ of degree $c$.\Comment{proof of Lemma~\ref{lem:cover}}
\State Set row $a$ of $M$ to $x^{c+a-1}\bmod f$ for $a\in[c]$.
\State For each nonzero $\zz\in\ff^{1\times c}$, set $(\tau(\zz),a(\zz))$ to the pair $(\tau,a)$ with $\tau\in\{0,\ldots,\sigma-1\}$, $a\in[c]$, $c\tau+a<q$, and $x^{c\tau+a-1}\bmod f=\zz$.
\Repeat
  \State Draw the row shifts $\uu_1,\ldots,\uu_t$ and the block shifts $\vv_1,\ldots,\vv_r$ independently and uniformly from $\ff^{1\times c}$.\Comment{Definition~\ref{def:shift}}
  \State Set $E$ to the matrix with the sub-rows $E_{j,\calI_k}=\uu_j+\vv_k$ and $B=K_{\mathrm{blk}}+E$ with the sub-rows $\bb_{jk}=B_{j,\calI_k}$.
\Until{$B$ satisfies the degree bounds with parameter $\lambda$}\Comment{Definition~\ref{def:balanced}}
\For{$\tau=0,\ldots,\sigma-1$}\Comment{stages for $B$, Sec.~\ref{subsec:schedule}}
  \If{$\tau\ge1$}
    \State Apply the CNOT circuit for $C_M$ to every block.\Comment{proof of Lemma~\ref{lem:schedule}}
  \EndIf
  \State Apply the CNOT gates from wire $(k,a(\bb_{jk}))$ to target wire $j$ for the pairs $(j,k)$ with $\bb_{jk}\ne\zero$ and $\tau(\bb_{jk})=\tau$, in layers by an edge coloring.
\EndFor
\State Apply the CNOT circuit for $C_{M^{1-\sigma}}$ to every block.\Comment{proof of Lemma~\ref{lem:schedule}}
\State Apply the CNOT circuit for $C_{T(R)}$ with $R=[E\mid K_{\mathrm{res}}]$.\Comment{Lemma~\ref{lem:rectangle}}
\State \Return the CNOT circuit of the gates applied above.
\end{algorithmic}
\end{algorithm}

The next theorem bounds the depth of a register addition and shows that Algorithm~\ref{alg:guaranteed} returns circuits within this depth bound in expected polynomial time and that the leading term of this bound is optimal.
\begin{theorem}[Depth of a register addition]
\label{thm:addition}
There is a constant $\kappa$ with the following property.
Let $s$ and $t$ be positive integers with $|s-t|\le1$ and $m=\max\{s,t\}\ge2$, and let $K\in\ff^{t\times s}$.
Then,
\begin{equation}
 d_{\mathrm{CNOT}}(T(K))\le\frac{m}{\log_2 m}\left(1+\kappa\frac{\log_2\log_2 m}{\log_2 m}\right).
 \label{eq:addition-bound}
\end{equation}
Moreover, every output of Algorithm~\ref{alg:guaranteed} on input $K$ implements $C_{T(K)}$ and has depth at most the right-hand side of Eq.~\eqref{eq:addition-bound}.
The expected running time of Algorithm~\ref{alg:guaranteed} is polynomial in $m$.
Conversely, some $K'\in\ff^{t\times s}$ satisfies
\begin{equation}
 d_{\mathrm{CNOT}}(T(K'))\ge\frac{m}{\log_2 m}\qty(1-\frac{3}{\log_2 m}),
 \label{eq:addition-lower}
\end{equation}
and the leading term $m/\log_2 m$ of Eq.~\eqref{eq:addition-bound} is optimal.
\end{theorem}

\begin{proof}[Proof of Theorem~\ref{thm:addition}]
Using $\ell=\lceil\log_2 m\rceil$ as in Algorithm~\ref{alg:guaranteed}, we say that an input $K$ is in the direct case if $m=1$ or $16\ell^3>m$, and in the staged case otherwise.
In the direct case, the output is the direct circuit, which implements $C_{T(K)}$ and has depth at most $m$ by the edge coloring used for Eq.~\eqref{eq:direct}.

\emph{Parameters.}
In the staged case, $m\geq 2$ and $16\ell^3\le m$, and thus the positive integers $c'$ with $8\cdot2^{c'}\ell^3\le m$ include $c'=1$.
Every such $c'$ satisfies $2^{c'}\le m/(8\ell^3)<m$, i.e., $c'<\log_2 m$, and thus the maximum $c$ of these integers exists and satisfies $c<\log_2 m\le\ell$.
Since $|s-t|\le1$ gives $s\ge m-1\ge\log_2 m>c$, the block width $c$ belongs to $[s]$, as required in Sec.~\ref{subsec:blocks}.
We apply Secs.~\ref{subsec:blocks} to~\ref{subsec:rank} and Lemma~\ref{lem:finite} with this $c$ and with the matrix $M$, the stages $\tau(\zz)$, and the positions $a(\zz)$ that Algorithm~\ref{alg:guaranteed} computes.
We have $\mu=m/q\ge\max\{t,rc\}/q$ because $m\ge t$ and $m\ge s\ge rc$, and Eq.~\eqref{eq:parameters} gives $0<\varepsilon\le1$ and a positive integer $\lambda\ge(1+\varepsilon)\mu$.
Since the repeat loop draws the row shifts and the block shifts independently and uniformly, Lemma~\ref{lem:shift} applies to each iteration with these $\mu$, $\varepsilon$, and $\lambda$.
The definition of $c$ also gives $8\cdot2^{c+1}\ell^3>m\ge8\cdot2^c\ell^3$, and thus
\begin{equation}
 \frac{m}{16\ell^3}<q\le\frac{m}{8\ell^3},
 \label{eq:basic}
\end{equation}
which gives $8\ell^3\le\mu<16\ell^3$.

\emph{Number of iterations.}
By Lemma~\ref{lem:shift}, the probability that the matrix $B$ of one iteration does not satisfy the degree bounds with parameter $\lambda$ is at most
\begin{equation}
 \qty(r(q-1)+t\sigma)\exp\qty(-\frac{\varepsilon^2\mu}3)\le2mq\exp\qty(-\frac{8\ell}3)\le2mq\,m^{-3}\le\frac1m.
\end{equation}
The first inequality follows from $\max\{r,t\}\le m$, $\sigma\le q-1$, and $\varepsilon^2\mu/3=\mu/(3\ell^2)\ge8\ell/3$, the second from $\ell\ge\log_2 m=\ln m/\ln2$ and $8/(3\ln2)>3$, and the third from $2q\le m$, which holds by Eq.~\eqref{eq:basic}.
Since the iterations are independent, the expected number of iterations is at most $1/(1-1/m)=m/(m-1)$.

\emph{Depth.}
When the repeat loop ends, the matrix $B$ of the last iteration satisfies the degree bounds with parameter $\lambda$, and the output is the staged circuit for the shift matrix $E$ of this iteration.
By Lemma~\ref{lem:finite}, every output implements $C_{T(K)}$ and has depth at most the right-hand side of Eq.~\eqref{eq:finite}, which satisfies
\begin{align}
 &\sigma\lambda+\sigma c^2+(c+1+s-rc)\qty(2\lceil\log_2 m\rceil+1)\nonumber\\
 &\qquad\le\qty(\frac qc+1)\qty(\qty(1+\frac1\ell)\mu+1)+\qty(\frac qc+1)c^2+2c(2\ell+1)\nonumber\\
 &\qquad=\qty(1+\frac1\ell)\frac mc+\qty(1+\frac1\ell)\mu+\frac qc+1+qc+c^2+2c(2\ell+1)\nonumber\\
 &\qquad<\qty(1+\frac1\ell)\frac mc+32\ell^3+\frac m{8\ell^3}+\frac m{8\ell^2}+7\ell^2+1.
\end{align}
The first inequality follows from $\sigma=\lceil(q-1)/c\rceil<q/c+1$, $\lambda<(1+1/\ell)\mu+1$, $s-rc\le c-1$, and $\lceil\log_2 m\rceil=\ell$, and the equality from $\mu=m/q$.
The last inequality follows from Eq.~\eqref{eq:basic} and $1\le c\le\ell$, which give $(1+1/\ell)\mu<32\ell^3$, $q/c\leq m/(8\ell^3)$, $qc\leq m/(8\ell^2)$, and $c^2+2c(2\ell+1)\leq 7\ell^2$.
Since $\ell^5\le m$ for all sufficiently large $m$, the terms after $(1+1/\ell)m/c$ in the last line are $O(m/\ell^2)$.
The term $(1+1/\ell)m/c$ is given by
\begin{equation}
 \qty(1+\frac1\ell)\frac mc=\frac m{\log_2 m}+\frac{(\log_2 m-c)\,m}{c\log_2 m}+\frac m{\ell c}.
\end{equation}
Equation~\eqref{eq:basic} gives $\log_2 m-c<3\log_2\ell+4$, which is $O(\log_2\log_2 m)$ because $\ell<\log_2 m+1$, and thus $c\ge(\log_2 m)/2$ for all sufficiently large $m$.
The second term is therefore $O(m\log_2\log_2 m/(\log_2 m)^2)$.
Since $\ell\ge\log_2 m$ and $c\ge(\log_2 m)/2$, the third term and the $O(m/\ell^2)$ terms after $(1+1/\ell)m/c$ are $O(m/(\log_2 m)^2)$.
The implied constants and thresholds in these bounds do not depend on $K$ or on the shifts, because $\ell$, $c$, $q$, and $\mu$ depend only on $m$.
Thus, for all sufficiently large $m$, every output on every input in the staged case has depth at most
\begin{equation}
 \qty(1+\frac1\ell)\frac mc+O\qty(\frac m{\ell^2})
 =\frac m{\log_2 m}+O\qty(\frac{m\log_2\log_2 m}{(\log_2 m)^2}).
 \label{eq:explicit}
\end{equation}

\emph{Choice of $\kappa$.}
For all sufficiently large $m$, every input is in the staged case, because $16\ell^3<16(\log_2 m+1)^3\le m$.
Equation~\eqref{eq:explicit} thus gives a constant $\kappa_0$ and an integer $m_0\ge2$ such that, for all $m\ge m_0$, every output has depth at most the right-hand side of Eq.~\eqref{eq:addition-bound} with $\kappa=\kappa_0$.
For each of the finitely many pairs $(s,t)$ with $2\le m<m_0$, every output has depth at most $m$ in the direct case and at most the right-hand side of Eq.~\eqref{eq:finite} in the staged case, and these bounds depend only on $s$ and $t$.
Since $\log_2\log_2 m >0$ for $m\ge3$, the right-hand side of Eq.~\eqref{eq:addition-bound} is increasing and unbounded in $\kappa$.
Thus, there is a $\kappa\ge\kappa_0$ such that, for each pair $(s,t)$ with $2\le m<m_0$, the right-hand side of Eq.~\eqref{eq:addition-bound} is at least these bounds.
With this $\kappa$, every output has depth at most the right-hand side of Eq.~\eqref{eq:addition-bound} for all $m\ge2$.
By the bound on the expected number of iterations, Algorithm~\ref{alg:guaranteed} returns a CNOT circuit on every input with probability $1$, and thus the definition of $d_{\mathrm{CNOT}}$ gives Eq.~\eqref{eq:addition-bound}.

\emph{Running time.}
Outside the repeat loop, every step takes time polynomial in $m$.
This running time follows from the edge-coloring algorithms~\cite{Cole_2001,Alon_2003} in the direct case and from Lemmas~\ref{lem:cover} and~\ref{lem:finite} with $q\le m$ from Eq.~\eqref{eq:basic} in the staged case.
One iteration of the repeat loop computes the $tr\le m^2$ sub-rows $\bb_{jk}$ and counts at most $m$ indices or blocks for each of the $r(q-1)+t\sigma\le2mq$ pairs in condition~1 and condition~2 of Definition~\ref{def:balanced}, which takes time polynomial in $m$.
By the bound on the expected number of iterations, the expected running time is polynomial in $m$.

\emph{Lower bound.}
A CNOT layer on the $s+t\le2m$ qubits is specified by its set of control qubits, which has at most $2^{2m}$ choices, and by a target qubit for each of its at most $m$ control qubits, which have at most $(2m)^m$ choices in total.
Thus, for a nonnegative integer $d$, CNOT circuits of depth at most $d$ on these qubits implement at most $\qty(2^{2m}(2m)^m)^d=2^{d(m\log_2 m+3m)}$ operators.
Since $\min\{s,t\}\ge m-1$, the $2^{st}\ge2^{m(m-1)}$ matrices $K'\in\ff^{t\times s}$ give distinct operators $C_{T(K')}$ by Eq.~\eqref{eq:register addition}, and thus some $K'$ satisfies $d_{\mathrm{CNOT}}(T(K'))\ge(m-1)/(\log_2 m+3)$.
Multiplying by $(\log_2 m)^2(\log_2 m+3)>0$ shows that $(m-1)/(\log_2 m+3)\ge(m/\log_2 m)(1-3/\log_2 m)$ is equivalent to $(\log_2 m)^2\le9m$.
Since $\log_2 m\le2\sqrt m$ for every $m\ge1$, this inequality holds, and thus the bound on $d_{\mathrm{CNOT}}(T(K'))$ gives Eq.~\eqref{eq:addition-lower}.
\end{proof}
The parameters of Eq.~\eqref{eq:parameters} also determine the coefficient of the second-order term in the depth bound for the outputs of Algorithm~\ref{alg:guaranteed}.
\begin{remark}
\label{rem:second-order}
By the proof of Theorem~\ref{thm:addition}, every output of Algorithm~\ref{alg:guaranteed} has depth at most $m/\log_2 m+(\log_2 m-c)m/(c\log_2 m)+O(m/(\log_2 m)^2)$ for all sufficiently large $m$.
Since $\log_2\ell=\log_2\log_2 m+o(1)$, the bound $\log_2 m-c<3\log_2\ell+4$ from Eq.~\eqref{eq:basic} gives $\log_2 m-c\le(3+o(1))\log_2\log_2 m$ and thus $c=(1-o(1))\log_2 m$.
The term $(\log_2 m-c)m/(c\log_2 m)$ is at most $(3+o(1))m\log_2\log_2 m/(\log_2 m)^2$, and since $O(m/(\log_2 m)^2)$ is $o(m\log_2\log_2 m/(\log_2 m)^2)$, every output has depth at most
\begin{equation}
 \frac m{\log_2 m}+(3+o(1))\frac{m\log_2\log_2 m}{(\log_2 m)^2}.
\end{equation}
\end{remark}

\section{Synthesis of Clifford circuits with the optimal leading constant}
\label{sec:worst-case-depths}
In this section, we prove Theorem~\ref{thm:main}.
We first bound the depth of the triangular CNOT circuits and the CZ circuits by applying Theorem~\ref{thm:addition} and Eq.~\eqref{eq:direct} to the splits of the recursion outlined in Sec.~\ref{sec:main result}.
The upper bounds of Theorem~\ref{thm:main} follow from the decompositions of the four classes into these circuits, and the lower bounds follow from counting circuits of bounded depth.
Reference~\cite{Malcolm_2026} obtained the lower bound for Clifford operators by counting circuits of one- and two-qubit Clifford gates.
We include a counting argument of the same kind because the argument gives the lower bounds for all four classes.

\begin{proposition}[Depth of triangular CNOT circuits and CZ circuits]
\label{prop:triangular-cz}
As $n\to\infty$, every $L\in\calL_n$ and every $\Gamma\in\Alt(n,2)$ satisfy
\begin{align}
 d_{\mathrm{CNOT}}(L)&\le\frac{n}{\log_2 n}\qty(1+O\qty(\frac{\log_2\log_2 n}{\log_2 n})),
 \label{eq:triangular-cnot}\\
 d(\CZ_\Gamma)&\le\frac{n}{\log_2 n}\qty(1+O\qty(\frac{\log_2\log_2 n}{\log_2 n})),
 \label{eq:triangular-cz}
\end{align}
where the implied constants do not depend on $L$ or $\Gamma$.
Moreover, a randomized algorithm takes $L$ or $\Gamma$ as input and returns, in expected time polynomial in $n$, a CNOT circuit that implements $C_L$ or a circuit that implements $\CZ_\Gamma$, respectively, whose depth obeys Eqs.~\eqref{eq:triangular-cnot} and ~\eqref{eq:triangular-cz}.
\end{proposition}

\begin{proof}
For $n\ge2$, the split of the register of all $n$ qubits takes the first $s=\lceil n/2\rceil$ qubits as the source register and the other $t=\lfloor n/2\rfloor$ qubits as the target register.
Splitting $L$ and $\Gamma$ after row $s$ and column $s$ gives the submatrices of Sec.~\ref{sec:main result} with $L_{11}\in\calL_s$, $L_{22}\in\calL_t$, $\Gamma_{11}\in\Alt(s,2)$, $\Gamma_{22}\in\Alt(t,2)$, and $L_{21},\Gamma_{21}\in\ff^{t\times s}$.
The arguments for $C_L$ and $\CZ_\Gamma$ in Sec.~\ref{sec:main result} do not use $s=t$ and give
\begin{equation}
 C_L=C_{T(K)}\qty(C_{L_{11}}\otimes C_{L_{22}}),\qquad
 \CZ_\Gamma=H(0^s1^t)\,C_{T(\Gamma_{21})}\,H(0^s1^t)\qty(\CZ_{\Gamma_{11}}\otimes\CZ_{\Gamma_{22}}),
\end{equation}
where $K=L_{21}L_{11}^{-1}\in\ff^{t\times s}$.
We split $C_{L_{11}}$ and $\CZ_{\Gamma_{11}}$ on the source register and $C_{L_{22}}$ and $\CZ_{\Gamma_{22}}$ on the target register in the same way, with $s$ and $t$ instead of $n$, respectively, and repeat the split until every register has one qubit.
This recursion expresses $C_L$ and $\CZ_\Gamma$ as circuits of register additions and Hadamard gates.

We say that the register of all $n$ qubits is at level $1$ and that the two registers of the split of a register at level $j$ are at level $j+1$, and we call the register addition of this split a register addition at level $j$.
Since the split of a register of $x$ qubits gives registers of $\lceil x/2\rceil$ and $\lfloor x/2\rfloor$ qubits, the two registers of every register addition differ in size by at most one.
By induction on $j$ with $\lceil\lceil y\rceil/2\rceil=\lceil y/2\rceil$ and $\lfloor\lfloor y\rfloor/2\rfloor=\lfloor y/2\rfloor$ for every real number $y\ge0$, each register at level $j$ has at least $\lfloor n/2^{j-1}\rfloor$ and at most $\lceil n/2^{j-1}\rceil$ qubits.
Thus, the larger register of each register addition at level $j$ has $m$ qubits with $\lfloor n/2^j\rfloor\le m\le m_j\coloneqq\lceil n/2^j\rceil$, and register additions appear only at the levels $j\le\lceil\log_2 n\rceil$.
In both circuits, the register additions at level $j$ act on disjoint registers and act after the register additions at the levels larger than $j$.
The depth of each circuit is therefore at most the sum over $j$ of the largest depth of the register additions at level $j$.
For each register addition, we use the shallower of the direct circuit and the output of Algorithm~\ref{alg:guaranteed}, and this shallower circuit has depth at most $m$ by Eq.~\eqref{eq:direct} and, when $m\ge2$, at most the right-hand side of Eq.~\eqref{eq:addition-bound} by Theorem~\ref{thm:addition}.

We bound the depths of the register additions at the levels $j\le J$ by Theorem~\ref{thm:addition} and those at the levels $j>J$ by Eq.~\eqref{eq:direct}, where we choose $J=\lceil2\log_2\log_2 n\rceil$ so that $\log_2 m\ge\log_2 n-O(\log_2\log_2 n)$ at the levels $j\le J$ and the sizes $m_j$ at the levels $j>J$ sum to $O(n/(\log_2 n)^2)$.
For $j\le J$ and all sufficiently large $n$, every register addition at level $j$ satisfies $m\ge\lfloor n/2^J\rfloor\ge2$ and $\log_2 m\ge\log_2 n-2\log_2\log_2 n-2$.
By Theorem~\ref{thm:addition}, the depth of each such register addition is at most
\begin{align}
 \frac m{\log_2 m}\qty(1+\kappa\frac{\log_2\log_2 m}{\log_2 m})
 &\le\frac{m_j}{\log_2 n-2\log_2\log_2 n-2}\qty(1+O\qty(\frac{\log_2\log_2 n}{\log_2 n}))\nonumber\\
 &=\frac{m_j}{\log_2 n}\qty(1+O\qty(\frac{\log_2\log_2 n}{\log_2 n})).
\end{align}
The inequality follows from $m\le m_j$, the lower bound on $\log_2 m$, and $\log_2\log_2 m/\log_2 m\le2\log_2\log_2 n/\log_2 n$, which holds because $\log_2 m\ge(\log_2 n)/2$ for all sufficiently large $n$.
The implied constants depend only on the constant $\kappa$ of Theorem~\ref{thm:addition} and do not depend on $j$, $L$, or $\Gamma$.
Since $m_j\le n/2^j+1$ and $2^J\ge(\log_2 n)^2$, the sizes $m_j$ satisfy
\begin{equation}
 \sum_{j=1}^{J}m_j\le n+J,\qquad
 \sum_{j=J+1}^{\lceil\log_2 n\rceil}m_j\le\frac n{(\log_2 n)^2}+\lceil\log_2 n\rceil.
\end{equation}
Thus, the levels $j\le J$ contribute depth at most $(n/\log_2 n)(1+O(\log_2\log_2 n/\log_2 n))$ and the levels $j>J$ contribute depth $O(n/(\log_2 n)^2)$, which gives Eqs.~\eqref{eq:triangular-cnot} and ~\eqref{eq:triangular-cz}.

The recursion applies $n-1$ splits, each of which computes $K=L_{21}L_{11}^{-1}$ or $\Gamma_{21}$ and the direct circuit in time polynomial in $n$ and runs Algorithm~\ref{alg:guaranteed} in expected time polynomial in $n$ by Theorem~\ref{thm:addition}.
Thus, the expected running time of the recursion is polynomial in $n$.
\end{proof}

We now restate and prove Theorem~\ref{thm:main}.

\mainresult*

\begin{proof}
\emph{Upper bounds.}
Proposition~\ref{prop:triangular-cz} gives the upper bound for CZ circuits.
For a stabilizer state $\ket{\psi}$, Ref.~\cite[Theorem~1]{Van_den_Nest_2004} gives $\Gamma\in\Alt(n,2)$ and a tensor product $V=V_1\otimes \cdots\otimes V_n$ of single-qubit Clifford operators $V_j\in\calC_1$ with $\ket{\psi}=V\CZ_\Gamma H^{\otimes n}\ket{0^n}$.
Since $H^{\otimes n}$ and $V$ consist of single-qubit Clifford gates, $d(\ket{\psi})\le d(\CZ_\Gamma)$, and Proposition~\ref{prop:triangular-cz} gives the upper bound for stabilizer states.
For $A\in\GL(n,2)$, Gaussian elimination with row exchanges gives a permutation matrix $P$ and matrices $L,L'\in\calL_n$ with $PA=LL'^\top$, since every invertible triangular matrix over $\ff$ has all diagonal entries equal to $1$.
Since the gate $\CNOT_{i\to j}$ has the matrix $I_n+\ee_j\ee_i^\top$, whose transpose is the matrix of $\CNOT_{j\to i}$, exchanging the control and the target of every gate and reversing the gate order in a CNOT circuit for $C_{L'}$ gives a CNOT circuit of the same depth for $C_{L'^\top}$.
The permutation $C_{P^{-1}}$ takes at most six CNOT layers, as $C_Q$ does in Eq.~\eqref{eq:canonical-depth}.
Since $C_A=C_{P^{-1}}C_LC_{L'^\top}$, we have $d_{\mathrm{CNOT}}(A)\le d_{\mathrm{CNOT}}(L)+d_{\mathrm{CNOT}}(L')+6$, and Proposition~\ref{prop:triangular-cz} gives the upper bound for CNOT circuits.
For $U\in\calC_n$, Eq.~\eqref{eq:canonical-depth} and Proposition~\ref{prop:triangular-cz} applied to $\Delta_1$, $\Delta_2$, $\Gamma_1$, and $\Gamma_2$ give the upper bound for Clifford operators.
For the algorithm of Theorem~\ref{thm:main}, Lemma~\ref{lem:canonical-form}, Gaussian elimination, and the construction in the proof of Ref.~\cite[Theorem~1]{Van_den_Nest_2004} compute the decompositions of $U$, $A$, and $\ket{\psi}$ used above from the inputs in time polynomial in $n$.
This construction determines $V$ up to Pauli gates, and the signs of the stabilizer generators determine these Pauli gates.
The algorithm of Proposition~\ref{prop:triangular-cz} returns circuits for the operators $C_{\Delta_\nu}$, $C_L$, $C_{L'}$, $\CZ_{\Gamma_\nu}$, and $\CZ_\Gamma$ of these decompositions in expected time polynomial in $n$.
For $C_A$, we change the circuit for $C_{L'}$ into a circuit for $C_{L'^\top}$ as above.
Composing these circuits with the single-qubit Clifford gates of these decompositions and with the CNOT layers for $C_Q$ or $C_{P^{-1}}$ gives a circuit that implements $U$, $C_A$, or $\CZ_\Gamma$ or prepares $\ket{\psi}$.
By Proposition~\ref{prop:triangular-cz}, the depth of this circuit obeys the corresponding upper bound with an implied constant that does not depend on the input.

\emph{Lower bounds.}
A CNOT layer is specified by its set of control qubits, which has at most $2^n$ choices, and by a target qubit for each of its at most $n/2$ control qubits, which have at most $n^{n/2}$ choices in total.
For a nonnegative integer $d$, the CNOT gates of a circuit of depth at most $d$ can be arranged into $d$ CNOT layers, some of which can be empty, and the single-qubit Clifford gates lie in the $d+1$ positions before the first layer, between consecutive layers, and after the last layer.
Each of these $d+1$ operators has at most $|\calC_1|^n=24^n$ choices.
Thus, circuits of depth at most $d$ implement at most
\begin{equation}
 \qty(2^nn^{n/2})^d\,24^{n(d+1)}=2^{d(\frac12n\log_2 n+O(n))+O(n)}
 \label{eq:circuit-count}
\end{equation}
operators and prepare at most the same number of states.
By Eq.~\eqref{eq:group order}, $\log_2|\calC_n|=2n^2+O(n)$.
Since $|\GL(n,2)|=\prod_{j=0}^{n-1}(2^n-2^j)$, we have $\log_2|\GL(n,2)|=n^2+O(n)$, and distinct matrices $A$ give distinct operators $C_A$.
For $\Gamma\in\Alt(n,2)$ and $i<j$, the coefficients of $\ket{\ee_i+\ee_j}$ and $\ket{0^n}$ in the graph state $\ket{\psi_\Gamma}$ differ by the factor $(-1)^{\gamma_{ij}}$.
The $2^{n(n-1)/2}$ matrices in $\Alt(n,2)$ thus give graph states of which no two differ only by a global phase, and distinct CZ operators.
If every element of one of the four classes has depth at most $d$, the right-hand side of Eq.~\eqref{eq:circuit-count} is at least $|\calC_n|$ for Clifford operators, $|\GL(n,2)|$ for CNOT circuits, and $2^{n(n-1)/2}$ for CZ circuits and for stabilizer states.
Taking the logarithm of these inequalities and dividing by $\frac12n\log_2 n+O(n)$ gives
\begin{align*}
 d&\ge\frac{4n}{\log_2 n}\qty(1-O\qty(\frac1{\log_2 n}))&&\text{for Clifford operators},\\
 d&\ge\frac{2n}{\log_2 n}\qty(1-O\qty(\frac1{\log_2 n}))&&\text{for CNOT circuits},\\
 d&\ge\frac{n}{\log_2 n}\qty(1-O\qty(\frac1{\log_2 n}))&&\text{for CZ circuits and for stabilizer states}.
\end{align*}
For CNOT circuits, the bound applies to $D_{\mathrm{CNOT}}(n)$ because $d(C_A)\le d_{\mathrm{CNOT}}(A)$.
These lower bounds and the upper bounds give Theorem~\ref{thm:main}.
\end{proof}

\section{Numerical experiments}
\label{sec:numerics}
In this section, we present numerical experiments on the synthesis of uniformly random Clifford operators with at most $4096$ qubits.
At these sizes, Algorithm~\ref{alg:guaranteed} returns the direct circuit for every register addition, because the staged case requires $m\ge2$ and $16\lceil\log_2 m\rceil^3\le m$, which first hold together at $m=65536$.
In Sec.~\ref{subsec:finite-limits}, we choose the parameters of the staged circuit by the bound of Lemma~\ref{lem:finite} and identify two requirements that keep the block width small at these sizes.
In Sec.~\ref{subsec:heuristic}, we give a heuristic that drops these two requirements, and 
in Sec.~\ref{subsec:numerics-results}, we compare the two resulting constructions with our implementation of the construction of Ref.~\cite{Maslov_2022}.

\subsection{Limits of the guaranteed construction at finite sizes}
\label{subsec:finite-limits}
We consider a register addition with $s$ source wires and $t$ target wires and a block width $c\in[s]$, where $m=\max\{s,t\}$, $q=2^c$, $r=\lfloor s/c\rfloor$, and $\sigma=\lceil(q-1)/c\rceil$ as in Sec.~\ref{sec:synthesis of a register addition}.
Instead of the choice of the parameters in Eq.~\eqref{eq:parameters}, let $\lambda_c$ be the smallest positive integer $\lambda$ for which some $\mu\ge\max\{t,rc\}/q$ and $\varepsilon\in(0,1]$ satisfy
\begin{equation}
 \lambda\ge(1+\varepsilon)\mu\qquad\text{and}\qquad\qty(r(q-1)+t\sigma)\exp\qty(-\frac{\varepsilon^2\mu}3)<1.
 \label{eq:lambda-c}
\end{equation}
Here, Lemma~\ref{lem:finite} gives
\begin{equation}
 d_{\mathrm{CNOT}}(T(K))\le\sigma\lambda_c+\sigma c^2+(c+1+s-rc)\qty(2\lceil\log_2 m\rceil+1).
 \label{eq:finite-c}
\end{equation}

As in Sec.~\ref{sec:worst-case-depths}, we use the canonical form of Lemma~\ref{lem:canonical-form} and the recursive splits of Sec.~\ref{sec:main result}.
For each register addition, we take a block width $c$ that minimizes the right-hand side of Eq.~\eqref{eq:finite-c}, instead of the block width of Eq.~\eqref{eq:parameters}.
If this minimum is smaller than $m$, we use the shallower of the direct circuit and the staged circuit for the pair $(c,\lambda_c)$, and otherwise the direct circuit.
For the staged circuit, we use the zero shift matrix if $K_{\mathrm{blk}}$ satisfies the degree bounds with parameter $\lambda_c$.
Otherwise, we draw the row shifts and the block shifts independently and uniformly until $K_{\mathrm{blk}}+E$ satisfies these degree bounds.
Thus, every register addition has depth at most the smaller of $m$ and this minimum.
We call this construction the \emph{guaranteed construction}.

For $n\le4096$, where every register addition has $m\le2048$, the block width is kept at $c=1$ for $m\le512$ and at $c\le4$ for $m>512$ by two requirements that make the bound of Eq.~\eqref{eq:finite-c} hold for every $K$, i.e., (i) the same sequence of bases for all blocks and (ii) the degree bounds for every $K$.

\subsection{A heuristic with wider blocks}
\label{subsec:heuristic}
In this subsection, we outline a heuristic that uses the canonical form of Lemma~\ref{lem:canonical-form} and recursive splits but drops requirements~(i) and~(ii) of Sec.~\ref{subsec:finite-limits}.
In Appendix~\ref{app:heuristic}, we state the heuristic as Algorithms~\ref{alg:heuristic} and~\ref{alg:layers} in detail.

For a block width $c$, the heuristic divides all source wires into $b$ blocks whose sizes differ by at most one, where $b$ is the integer nearest to $s/c$.
As in Sec.~\ref{subsec:blocks}, for each nonzero sub-row of the addition matrix $K$, the heuristic places one CNOT gate from a wire of its block whose coefficient row equals the sub-row to the target wire of the sub-row.
Without requirement~(i), CNOT gates within a block prepare only the rows that target wires need from the block.
These CNOT gates can act in the same layer as gates between the registers on other wires of the block, in contrast to the $\sigma c^2$ layers of Lemma~\ref{lem:schedule}, which contain no gates between the registers.
Without requirement~(ii), we add no shift matrix, and in every layer a maximum matching~\cite{Hopcroft_1973} between source wires and target wires gives the gates between the registers.
Since the blocks cover all source wires and no shift matrix is added, the heuristic requires no register addition $C_{T(R)}$.
As a result, the heuristic can use wider blocks, and Table~\ref{tab:widths} in Appendix~\ref{app:heuristic} lists the block widths of the heuristic, which are $7$, $8$, and $9$ at $m=1024$ and $m=2048$.

For the gates between two registers, the heuristic forms the layers for every block width of Table~\ref{tab:widths} and keeps a block width with which these gates are complete after the fewest layers.
We split $C_{\Delta_\nu}$ and $\CZ_{\Gamma_\nu}$ of each factor $F_\nu$ of Lemma~\ref{lem:canonical-form} together as in Lemma~\ref{lem:joint-split}, and the CZ gates between two registers are then placed in the same way as the CNOT gates, with the same blocks.
The gates between two registers can share layers with the gates that the recursive splits place on the two registers.

\subsection{Comparison on random Clifford operators}
\label{subsec:numerics-results}
To see the finite-size performance of our synthesis algorithms, we compare the heuristic and the guaranteed construction with our implementation of the construction of Ref.~\cite{Maslov_2022}.
For each of $13$ values of $n$ from $8$ to $4096$, the inputs are 30 uniformly random $n$-qubit Clifford operators sampled with the algorithm of Ref.~\cite{Bravyi_2021}.
Every method receives only the stabilizer tableau of the input $U\in\calC_n$, i.e., the $2n$ operators $UX_jU^{-1}$ and $UZ_jU^{-1}$ for $j\in[n]$~\cite{Bravyi_2021}.
Figure~\ref{fig:numerics} shows the average depths of the three methods, and Table~\ref{tab:clifford} in Appendix~\ref{app:numerics} lists these values for every tested $n$.
The code for the three methods is available on GitHub.\footnote{\url{https://github.com/stamiya01/optimal_clifford_synthesis}}

\begin{figure}[!t]
\centering
\subfloat[Depth\label{fig:numerics-depth}]{\includegraphics[width=0.49\linewidth]{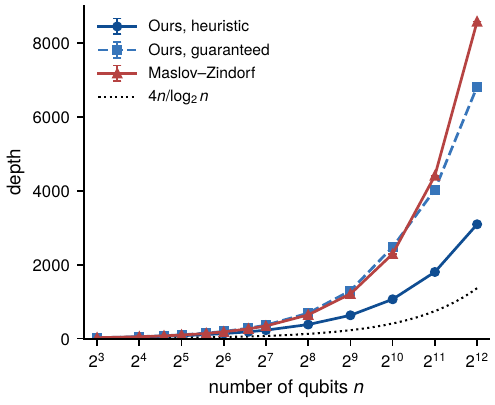}}\hfill
\subfloat[Depth divided by $n/\log_2 n$\label{fig:numerics-ratio}]{\includegraphics[width=0.49\linewidth]{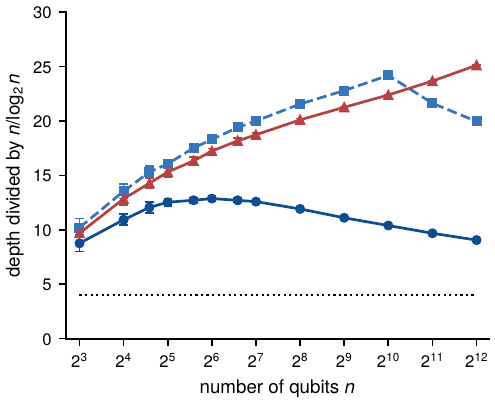}}
\caption{Average depth over 30 uniformly random Clifford operators on $n$ qubits for our heuristic, the guaranteed construction, and the construction of Ref.~\cite{Maslov_2022}.
Error bars show the standard deviation over the $30$ inputs.
The dotted curve is the leading term $4n/\log_2 n$ of the worst-case depth in (a) and the constant $4$ in (b).
In (b), the slope of the curve of the guaranteed construction changes at $n=1024$ because this construction uses the staged circuit with $c>1$ only for $n\ge2048$.}
\label{fig:numerics}
\end{figure}

The guaranteed construction gives a larger average depth than our implementation of the construction of Ref.~\cite{Maslov_2022} for $n\le1024$ and a smaller depth on every tested input with $n\ge2048$, with an average depth $21\%$ smaller at $n=4096$.
This is because by Sec.~\ref{subsec:finite-limits}, the guaranteed construction uses the staged circuit with $c>1$ only for $n\ge2048$.
On every tested input with $n\ge16$, the heuristic gives a smaller depth than this implementation, and at $n=4096$ the average depth of the heuristic is $64\%$ smaller.
Thus, beyond the asymptotic bound of Theorem~\ref{thm:main}, we obtain a heuristic that performs well at the tested sizes.

To see how fast the ratio of the average depth to $n/\log_2 n$ approaches the optimal leading constant $4$, we show this ratio in Fig.~\ref{fig:numerics-ratio}.
The ratio of the heuristic decreases only from $12.9$ at $n=64$ to $9.1$ at $n=4096$, and the ratio of the guaranteed construction from $24.2$ at $n=1024$ to $20.0$ at $n=4096$.
This slow decrease is consistent with the bound of Remark~\ref{rem:second-order}, i.e., the second-order term of the bound is smaller than the leading term only by the factor $(3+o(1))\log_2\log_2 m/\log_2 m$.
Much larger $n$ is thus needed to see the convergence of the ratio to the optimal leading constant.

\section{Conclusion}
\label{sec:conclusion}
In this work, we have shown that every $n$-qubit Clifford operator can be implemented in depth at most $(4+o(1))n/\log_2 n$ with all-to-all connectivity and without auxiliary qubits.
A randomized algorithm finds such a circuit in expected polynomial time.
Together with the lower bound of Ref.~\cite{Malcolm_2026}, this upper bound gives $D_{\mathrm{Cl}}(n)=(4+o(1))n/\log_2 n$.
Before this work, the worst-case depth was known to grow as $\Theta(n/\log n)$~\cite{Jiang_2020}, but the leading constant had not been determined.
The same construction gives the optimal leading constants $2$ for CNOT circuits and $1$ for CZ circuits and for stabilizer states.

The leading constant $4$ needs no optimization across the four circuits of the canonical form of Ref.~\cite{Bravyi_2021}.
For each of the two triangular CNOT circuits and the two CZ circuits of this form, our implementation gives depth at most $(1+o(1))n/\log_2 n$.
The recursive splits reduce these four circuits to register additions, so the four bounds follow from Theorem~\ref{thm:addition} for this single primitive.

In our experiments, the heuristic gives a smaller depth than our implementation of the construction of Ref.~\cite{Maslov_2022} on every tested input with $n\ge16$, and the guaranteed construction gives a smaller average depth than this implementation at $n=2048$ and $n=4096$.
The two requirements of Sec.~\ref{subsec:finite-limits} keep the block width of the guaranteed construction small, and our heuristic, which drops these requirements, performs well at the tested sizes.

The second-order term of $D_{\mathrm{Cl}}(n)$ and whether register additions attain the optimal leading constant with a linear number of auxiliary qubits~\cite{Jiang_2020,Folkertsma_2026} or with restricted connectivity~\cite{Maslov_2023,Brugiere_2025,Maslov_2026} remain open.
Both constructions can be used in protocols that apply uniformly random Clifford operators~\cite{Knill_2008,Magesan_2012,Huang_2020}.
Our results pave the way for the efficient implementation of quantum error correction~\cite{Gottesman_1997,Gullans_2021,Darmawan_2024,Brown_2013}, quantum algorithms~\cite{van_den_Berg_2020,Miller_2024}, and quantum learning~\cite{Huang_2020,Park_2025,Li_2025}.

\section*{Acknowledgements}
This work was supported by JST [Moonshot R\&D][Grant Number JPMJMS256E].
The quantum circuits shown in this paper are drawn using \textsc{qpic} \cite{qpic}.

\appendix

\section{Details of the heuristic}
\label{app:heuristic}
In this appendix, we state the heuristic of Sec.~\ref{subsec:heuristic} as Algorithms~\ref{alg:heuristic} and~\ref{alg:layers} and show that the returned circuit implements the input operator if the procedure \textsc{Layers} ends.
Table~\ref{tab:widths} lists the block widths of the heuristic.

For a register addition $C_{T(K)}$ with $K\in\ff^{t\times s}$, a block width $c\le s$, and the $b$ blocks of Sec.~\ref{subsec:heuristic}, block $k\in[b]$ consists of the source wires with indices in $\mathcal{J}_k$, and wire $a$ of block $k$ is the $a$-th of these wires.
As in Sec.~\ref{subsec:blocks}, the sub-row $K_{j,\mathcal{J}_k}$ of target wire $j$ for block $k$ is the part of row $j$ of $K$ in the columns $\mathcal{J}_k$.
The bits on the wires of block $k$ change only by CNOT gates between two wires of block $k$, and thus these wires hold parities of the input bits of block $k$ with linearly independent coefficient rows.
Since these coefficient rows form a basis of $\ff^{1\times|\mathcal{J}_k|}$, every nonzero row $\zz\in\ff^{1\times|\mathcal{J}_k|}$ is the sum of the coefficient rows of a unique set $\mathcal{S}(\zz)$ of wires of block $k$.
For each nonzero sub-row $K_{j,\mathcal{J}_k}$, we place one CNOT gate from a wire of block $k$ whose coefficient row equals $K_{j,\mathcal{J}_k}$ to target wire $j$, and this gate adds the parity selected by the sub-row to target wire $j$.
We call this gate the gate for the sub-row, and the sub-row is \emph{pending} until this gate is placed.
If exactly one gate is placed for every nonzero sub-row and no other CNOT gate acts on a target wire, the parities added to target wire $j$ sum to $(K\xx)_j$.
Therefore, the gates on the two registers implement $C_{T(K)}$ if every block holds the input bits of the block at the end.

A row $\zz$ is \emph{needed} from block $k$ if a pending sub-row for block $k$ equals $\zz$.
For two wires $a$ and $a'$ in the set $\mathcal{S}(\zz)$ of a needed row $\zz$, the CNOT gate from wire $a'$ to wire $a$ removes wire $a'$ from $\mathcal{S}(\zz)$.
When the set consists of one wire, the coefficient row of this wire equals the needed row, and the gate for a pending sub-row equal to $\zz$ can be placed.
Once no sub-row for a block is pending, a CNOT circuit within the block restores the input bits of the block.
Gaussian elimination gives this CNOT circuit, which we call the \emph{restoration} of the block.

For one factor $F_\nu$ of Lemma~\ref{lem:canonical-form}, we split $C_L\CZ_\Gamma$ with $L=\Delta_\nu$ and $\Gamma=\Gamma_\nu$ by the next lemma.
In this split, the CNOT gates and the CZ gates between the registers both act after the operators on the two registers and hence on the same basis labels.
\begin{lemma}[Joint split]
\label{lem:joint-split}
Let $n\ge2$, $s=\lceil n/2\rceil$, and $t=n-s$, and let
\begin{equation}
 L=\begin{bmatrix}L_{11}&0\\ L_{21}&L_{22}\end{bmatrix}\in\calL_n,\qquad
 \Gamma=\begin{bmatrix}\Gamma_{11}&\Gamma_{21}^\top\\ \Gamma_{21}&\Gamma_{22}\end{bmatrix}\in\Alt(n,2),
\end{equation}
where $L_{11}\in\calL_s$, $L_{22}\in\calL_t$, $\Gamma_{11}\in\Alt(s,2)$, $\Gamma_{22}\in\Alt(t,2)$, and $L_{21},\Gamma_{21}\in\ff^{t\times s}$.
Let $K=L_{21}L_{11}^{-1}$ and $\Lambda=(L_{22}^{-1})^\top\Gamma_{21}L_{11}^{-1}$.
Then
\begin{equation}
 C_L\CZ_\Gamma=C_{T(K)}\,\CZ_{\Tilde{\Lambda}}\,\qty(C_{L_{11}}\CZ_{\Gamma_{11}}\otimes C_{L_{22}}\CZ_{\Gamma_{22}})\quad\text{with}\quad \Tilde{\Lambda}=\begin{bmatrix}
     0&\Lambda^\top\\
     \Lambda&0
 \end{bmatrix}\in\mathrm{Alt}(n,2).
 \label{eq:joint-split}
\end{equation}
\end{lemma}

\begin{proof}
We apply both sides to a computational basis state $\ket{\xx_0,\yy_0}$ with $\xx_0\in\ff^s$ and $\yy_0\in\ff^t$, and let $\xx=L_{11}\xx_0$ and $\yy=L_{22}\yy_0$.
Both sides apply the phase of $\CZ_\Gamma$ on $\ket{\xx_0,\yy_0}$ and give the computational basis state $\ket{\xx,L_{21}\xx_0+\yy}$, because $K\xx=L_{21}\xx_0$ and $\yy^\top\Lambda\xx=\yy_0^\top\Gamma_{21}\xx_0$.
\end{proof}

The operator $\CZ_{\Tilde{\Lambda}}$ is a product of CZ gates between the registers.
A CZ gate between target wire $j$ and a source wire that holds the parity $\ww\xx$ with $\ww\in\ff^{1\times s}$ applies the phase $(-1)^{(\ww\xx)y_j}$, where $y_j$ is the bit held by target wire $j$.
For each nonzero sub-row $\Lambda_{j,\mathcal{J}_k}$, we therefore place one CZ gate between target wire $j$ and a wire of block $k$ whose coefficient row equals $\Lambda_{j,\mathcal{J}_k}$.
We call this CZ gate the gate for the sub-row, and the sub-row is pending until this gate is placed.

In Eq.~\eqref{eq:joint-split}, $\CZ_{\Tilde{\Lambda}}$ acts before $C_{T(K)}$, but the matchings of Sec.~\ref{subsec:heuristic} do not keep this order of the CZ gates and the CNOT gates on a target wire.
A CNOT gate that precedes a CZ gate on the same target wire multiplies the phase by $(-1)^{(\ww\xx)(\ww'\xx)}$, where $\ww'\xx$ and $\ww\xx$ are the parities held by the source wires of the CNOT gate and of the CZ gate.
The product of these phases is $(-1)^{\xx^\top\Psi\xx}=(-1)^{\xx_0^\top\Omega\xx_0}$, where $\Psi$ is the sum of $\ww^\top\ww'$ over these pairs of gates, $\Omega=L_{11}^\top\Psi L_{11}$, and $\xx=L_{11}\xx_0$ as in the proof of Lemma~\ref{lem:joint-split}.
This product equals the phase of $\CZ_{\Omega+\Omega^\top}$ together with a $Z$ gate on every source wire $i$ with $\Omega_{ii}=1$.
Replacing $\Gamma_{11}$ by $\Gamma_{11}+\Omega+\Omega^\top$ cancels the phase of $\CZ_{\Omega+\Omega^\top}$, and we omit the $Z$ gates.
We omit the Pauli operators $O_1$ and $O_2$ of Lemma~\ref{lem:canonical-form}.
These omissions change the operator of the circuit by a Pauli operator, because conjugation by a Clifford operator maps Pauli operators to Pauli operators, and Pauli gates at the start of the circuit correct this change.
Since $\Omega+\Omega^\top$ is symmetric and its diagonal entries are $\Omega_{ii}+\Omega_{ii}=0$, we have $\Gamma_{11}+\Omega+\Omega^\top\in\Alt(s,2)$.
We therefore split $C_{L_{11}}\CZ_{\Gamma_{11}+\Omega+\Omega^\top}$ on the source register and $C_{L_{22}}\CZ_{\Gamma_{22}}$ on the target register by Lemma~\ref{lem:joint-split}, with $s$ and $t$ instead of $n$, respectively, and repeat the split until every register has one wire.

Since $\CZ_{\Gamma_{11}}$ acts before the gates between the registers and $\Omega$ is known only after these gates are placed, we form the layers from the last layer of the circuit to the first.
We index the layers in this order, with layer~$1$ as the last layer of the circuit.
The reversed order keeps the parities that the gates between the registers use, because every layer of CNOT gates within a block is self-inverse and every block holds the input bits before and after a register addition.
A wire is \emph{free} in layer $\eta$ if every two-qubit gate already placed on the wire lies in a layer with an index smaller than $\eta$.
A single-qubit gate occupies no layer and acts on its wire between the two-qubit gates placed earlier and the two-qubit gates placed later.
Single-qubit gates on the same wire act in the reverse order of their placement, and therefore Algorithm~\ref{alg:heuristic} places $S(\mathbf{p}_1)$ before $H(\mathbf{h})$, which acts before $S(\mathbf{p}_1)$ in Eq.~\eqref{eq:canonical-form}.
We start the layers of the gates between two registers at the smallest index of a layer in which a wire of the two registers is free.
Starting these layers early does not change the operator of the circuit, because every two-qubit gate is placed in a layer in which both of its wires are free and thus acts before every gate placed earlier on these wires.

\begin{algorithm}[htbp]
\caption{Heuristic synthesis of a Clifford operator.}
\label{alg:heuristic}
\small\begin{algorithmic}[1]
\Require The $2n$ operators $UX_jU^{-1}$ and $UZ_jU^{-1}$ for $j\in[n]$ of $U\in\calC_n$.
\Ensure A circuit implementing $U$.
\State Compute $\mathbf{h}$, $Q$, and, for $\nu\in\{1,2\}$, $O_\nu$, $\mathbf{p}_\nu$, $\Delta_\nu$, and $\Gamma_\nu$ with $U=F_1H(\mathbf{h})C_QF_2$ and $F_\nu=O_\nu C_{\Delta_\nu}\CZ_{\Gamma_\nu}S(\mathbf{p}_\nu)$.\Comment{Lemma~\ref{lem:canonical-form}}
\State \Call{Factor}{$\Delta_1,\Gamma_1,[n]$}.
\State Place $S(\mathbf{p}_1)$ and $H(\mathbf{h})$, and place the CNOT gates of the layers for $C_Q$ in reverse order, with each SWAP gate as three CNOT gates and each CNOT gate in the layer with the smallest index in which both wires of the gate are free.\Comment{Eq.~\eqref{eq:canonical-depth}}
\State \Call{Factor}{$\Delta_2,\Gamma_2,[n]$}, and place $S(\mathbf{p}_2)$.
\State Choose Pauli gates at the start of the circuit such that these Pauli gates and the placed gates map $X_j$ and $Z_j$ to $UX_jU^{-1}$ and $UZ_jU^{-1}$ for every $j\in[n]$.\label{line:pauli}
\State \Return the layers in decreasing order of their indices, with the placed single-qubit gates and these Pauli gates.
\Statex
\Procedure{Factor}{$L,\Gamma,W$}\Comment{gates of $C_L\CZ_\Gamma$ on the wires $W$}
  \If{$|W|\ge2$}
    \State $s\gets\lceil|W|/2\rceil$ and $t\gets|W|-s$.
    \State Let $W_1$ be the first $s$ wires of $W$ and $W_2$ the other $t$ wires, and split $L$ and $\Gamma$ after row and column $s$.
    \State $K\gets L_{21}L_{11}^{-1}$ and $\Lambda\gets(L_{22}^{-1})^\top\Gamma_{21}L_{11}^{-1}$.\Comment{Lemma~\ref{lem:joint-split}}
    \State $\Psi\gets$ \Call{Between}{$K,\Lambda,W_1,W_2$} and $\Omega\gets L_{11}^\top\Psi L_{11}$.
    \State \Call{Factor}{$L_{11},\Gamma_{11}+\Omega+\Omega^\top,W_1$}.
    \State \Call{Factor}{$L_{22},\Gamma_{22},W_2$}.
  \EndIf
\EndProcedure
\Statex
\Procedure{Between}{$K,\Lambda,W_1,W_2$}\Comment{gates between the registers}
  \State $s\gets|W_1|$ and $t\gets|W_2|$.
  \If{$K=\zero$ and $\Lambda=\zero$}
    \State \Return $\Psi=\zero\in\ff^{s\times s}$.
  \EndIf
  \ForAll{block widths $c\le s$ of Table~\ref{tab:widths} for $\max\{s,t\}$}
    \State $\mathcal{G}_c\gets$ \Call{Layers}{$K,\Lambda,W_1,W_2,c$}, run on a copy of the placed gates.\Comment{Algorithm~\ref{alg:layers}}
  \EndFor
  \State Choose a block width $c$ that minimizes the largest index of the layers of $\mathcal{G}_c$, and place the gates of $\mathcal{G}_c$.
  \State \Return $\Psi=\sum\ww^\top\ww'\in\ff^{s\times s}$ over the pairs of a CNOT gate and a CZ gate of $\mathcal{G}_c$ on the same target wire with the CNOT gate first in the order of the circuit, where $\ww'\xx$ and $\ww\xx$ are the parities held by the source wires of the CNOT gate and of the CZ gate.
\EndProcedure
\end{algorithmic}
\end{algorithm}

\begin{algorithm}[htbp]
\caption{Layers of the gates between two registers in Algorithm~\ref{alg:heuristic}.}
\label{alg:layers}
\small\begin{algorithmic}[1]
\Procedure{Layers}{$K,\Lambda,W_1,W_2,c$}\Comment{gates between the registers for the block width $c$}
  \State Divide $W_1$ into $b$ blocks of consecutive wires whose sizes differ by at most one, where $b$ is the integer nearest to $|W_1|/c$, and let $\mathcal{J}_k$ be the set of the indices in $W_1$ of the wires of block $k$.
  \State Mark as pending every nonzero sub-row $K_{j,\mathcal{J}_k}$, whose gate is a CNOT gate, and every nonzero sub-row $\Lambda_{j,\mathcal{J}_k}$, whose gate is a CZ gate.
  \State $\eta\gets$ the smallest index of a layer in which a wire of $W_1\cup W_2$ is free.
  \While{a sub-row is pending or a block does not hold the input bits}
    \ForAll{blocks $k$}
      \If{a sub-row for block $k$ is pending}
        \State \Call{Prepare}{$k,\eta$}.
      \ElsIf{block $k$ does not hold the input bits and every wire of block $k$ is free in layer $\eta$}
        \State Place in layer $\eta$ the next layer of the restoration of block $k$.
      \EndIf
    \EndFor
    \State Let $G$ be the bipartite graph that joins a source wire and a target wire, both free in layer $\eta$, if a pending sub-row of the target wire for the block of the source wire equals the coefficient row of the source wire.
    \State For each edge of a maximum matching of $G$, place in layer $\eta$ the gate for such a pending sub-row between the two wires of the edge.
    \State $\eta\gets\eta+1$.
  \EndWhile
  \State \Return the gates placed in this call.
\EndProcedure
\Statex
\Procedure{Prepare}{$k,\eta$}\Comment{CNOT gates within block $k$ in layer $\eta$}
  \State $\mathit{large}\gets\textbf{false}$.\Comment{whether a gate for a row $\zz$ with $|\mathcal{S}(\zz)|>2$ has been placed}
  \ForAll{wires $a$ of block $k$ whose coefficient rows are not needed, in increasing order of $a$}
    \If{wire $a$ is free in layer $\eta$}
      \State $\mathcal{Y}\gets$ the set of needed rows $\zz$ with $a\in \mathcal{S}(\zz)$.
      \If{$\mathit{large}$}
        \State Remove from $\mathcal{Y}$ the rows $\zz$ with $|\mathcal{S}(\zz)|>2$.
      \EndIf
      \If{$\mathcal{Y}\ne\emptyset$}
        \State Choose a row $\zz\in\mathcal{Y}$ with the smallest $|\mathcal{S}(\zz)|$.
        \If{a wire of $\mathcal{S}(\zz)$ other than wire $a$ is free in layer $\eta$}
          \If{$|\mathcal{S}(\zz)|>2$}
            \State $\mathit{large}\gets\textbf{true}$.
          \EndIf
        \State Choose such a wire $a'$, and place in layer $\eta$ the CNOT gate from wire $a'$ to wire $a$.

        \EndIf
      \EndIf
    \EndIf
  \EndFor
\EndProcedure
\end{algorithmic}
\end{algorithm}

The procedure \textsc{Layers} places at most one gate for every nonzero sub-row and no other gate on a target wire, and the procedure ends only when no sub-row is pending and every block holds the input bits.
Therefore, when the procedure ends, the CNOT gates of the procedure implement $C_{T(K)}$, and the CZ gates of the procedure apply the phase of $\CZ_{\Tilde{\Lambda}}$ times $(-1)^{\xx^\top\Psi\xx}$.
Since the replacement of $\Gamma_{11}$ by $\Gamma_{11}+\Omega+\Omega^\top$ cancels the phase $(-1)^{\xx^\top\Psi\xx}$ up to $Z$ gates, Lemma~\ref{lem:joint-split} and induction over the splits show that the gates placed by \textsc{Factor} implement $C_L\CZ_\Gamma$ up to a Pauli operator if every call of \textsc{Layers} ends.
With Eq.~\eqref{eq:canonical-form} and the Pauli gates of line~\ref{line:pauli} of Algorithm~\ref{alg:heuristic}, the returned circuit then implements $U$.
The procedure $\textsc{Layers}$ terminates on every input of our experiments.

\begin{table}[htb]
\centering
\caption{Block widths of the procedure \textsc{Between} for $m=\max\{s,t\}$.}
\label{tab:widths}
\vspace{1ex}
\begin{tabular}{@{}lccccccc@{}}
\toprule
$m$ & $[1,12]$ & $(12,24]$ & $(24,48]$ & $(48,96]$ & $(96,256]$ & $(256,768]$ & $(768,\infty)$\\
\midrule
Block widths & $1,2,3$ & $2,3,4$ & $3,4,5$ & $4,5,6$ & $5,6,7$ & $6,7,8$ & $7,8,9$\\
\bottomrule
\end{tabular}
\end{table}

\section{Average depths on random Clifford operators}
\label{app:numerics}
We list in Table~\ref{tab:clifford} the average depths that Fig.~\ref{fig:numerics} shows for the experiments of Sec.~\ref{subsec:numerics-results}.

\begin{table}[htb]
\centering
\caption{Average depth over $30$ uniformly random Clifford operators on $n$ qubits.}
\label{tab:clifford}
\vspace{1ex}
\begin{tabular}{@{}rrrr@{}}
\toprule
& & \multicolumn{2}{c}{Ours}\\
\cmidrule(lr){3-4}
$n$ & \begin{tabular}[b]{@{}c@{}}Ref.~\cite{Maslov_2022},\\ our implementation\end{tabular} & Heuristic & Guaranteed\\
\midrule
8 & 25.8 & 23.4 & 27.2\\
16 & 51.4 & 43.7 & 54.2\\
24 & 74.8 & 63.1 & 80.1\\
32 & 98.0 & 80.2 & 102.8\\
48 & 140.4 & 109.3 & 150.6\\
64 & 183.8 & 137.3 & 195.2\\
96 & 265.0 & 185.3 & 282.9\\
128 & 342.5 & 230.2 & 365.8\\
256 & 643.4 & 381.4 & 690.0\\
512 & 1209.3 & 631.7 & 1296.7\\
1024 & 2292.9 & 1064.5 & 2477.0\\
2048 & 4406.8 & 1802.6 & 4027.0\\
4096 & 8574.2 & 3091.7 & 6813.3\\
\bottomrule
\end{tabular}
\end{table}

\bibliography{bibliography}

@article{Bravyi_2021, title={{Hadamard}-Free Circuits Expose the Structure of the {Clifford} Group}, volume={67}, ISSN={1557-9654}, url={http://dx.doi.org/10.1109/TIT.2021.3081415}, DOI={10.1109/tit.2021.3081415}, number={7}, journal={IEEE Transactions on Information Theory}, publisher={Institute of Electrical and Electronics Engineers (IEEE)}, author={Bravyi, Sergey and Maslov, Dmitri}, year={2021}, month=jul, pages={4546--4563},
  note={DOI: \href{https://doi.org/10.1109/TIT.2021.3081415}{\nolinkurl{10.1109/TIT.2021.3081415}}}
}

@article{Maslov_2018, title={Shorter Stabilizer Circuits via {Bruhat} Decomposition and Quantum Circuit Transformations}, volume={64}, ISSN={1557-9654}, url={http://dx.doi.org/10.1109/TIT.2018.2825602}, DOI={10.1109/tit.2018.2825602}, number={7}, journal={IEEE Transactions on Information Theory}, publisher={Institute of Electrical and Electronics Engineers (IEEE)}, author={Maslov, Dmitri and Roetteler, Martin}, year={2018}, month=jul, pages={4729--4738},
  note={DOI: \href{https://doi.org/10.1109/TIT.2018.2825602}{\nolinkurl{10.1109/TIT.2018.2825602}}}
}

@article{Maslov_2022, title={Depth Optimization of {CZ}, {CNOT}, and {Clifford} Circuits}, volume={3}, ISSN={2689-1808}, url={http://dx.doi.org/10.1109/TQE.2022.3180900}, DOI={10.1109/tqe.2022.3180900}, journal={IEEE Transactions on Quantum Engineering}, publisher={Institute of Electrical and Electronics Engineers (IEEE)}, author={Maslov, Dmitri and Zindorf, Ben}, year={2022}, pages={1--8},
  note={Article 2500408. DOI: \href{https://doi.org/10.1109/TQE.2022.3180900}{\nolinkurl{10.1109/TQE.2022.3180900}}}
}

@article{Koenig_2014, title={How to efficiently select an arbitrary {Clifford} group element}, volume={55}, ISSN={1089-7658}, url={http://dx.doi.org/10.1063/1.4903507}, DOI={10.1063/1.4903507}, number={12}, journal={Journal of Mathematical Physics}, publisher={AIP Publishing}, author={Koenig, Robert and Smolin, John A.}, year={2014}, month=Dec,
  pages={122202},
  note={DOI: \href{https://doi.org/10.1063/1.4903507}{\nolinkurl{10.1063/1.4903507}}}
}

@article{Patel_2008, title={Optimal synthesis of linear reversible circuits}, volume={8}, ISSN={1533-7146}, url={http://dx.doi.org/10.26421/QIC8.3-4-4}, DOI={10.26421/qic8.3-4-4}, number={3\&4}, journal={Quantum Information and Computation}, publisher={Rinton Press}, author={Patel, K.N. and Markov, I.L. and Hayes, J.P.}, year={2008}, month=Mar, pages={282--294},
  note={DOI: \href{https://doi.org/10.26421/QIC8.3-4-4}{\nolinkurl{10.26421/QIC8.3-4-4}}}
}

@article{Brugiere_2021, title={Reducing the Depth of Linear Reversible Quantum Circuits}, volume={2}, ISSN={2689-1808}, url={http://dx.doi.org/10.1109/TQE.2021.3091648}, DOI={10.1109/tqe.2021.3091648}, journal={IEEE Transactions on Quantum Engineering}, publisher={Institute of Electrical and Electronics Engineers (IEEE)}, author={{Goubault de Brugi{\`e}re}, Timoth{\'e}e and Baboulin, Marc and Valiron, Beno{\^i}t and Martiel, Simon and Allouche, Cyril}, year={2021}, pages={1--22},
  note={Article 3102422. DOI: \href{https://doi.org/10.1109/TQE.2021.3091648}{\nolinkurl{10.1109/TQE.2021.3091648}}}
}

@inproceedings{Jiang_2020, title={Optimal Space-Depth Trade-Off of {CNOT} Circuits in Quantum Logic Synthesis}, ISBN={9781611975994}, url={http://dx.doi.org/10.1137/1.9781611975994.13}, DOI={10.1137/1.9781611975994.13}, booktitle={Proceedings of the 2020 ACM-SIAM Symposium on Discrete Algorithms (SODA)}, publisher={Society for Industrial and Applied Mathematics}, author={Jiang, Jiaqing and Sun, Xiaoming and Teng, Shang-Hua and Wu, Bujiao and Wu, Kewen and Zhang, Jialin}, year={2020}, month=Jan, pages={213--229},
  note={DOI: \href{https://doi.org/10.1137/1.9781611975994.13}{\nolinkurl{10.1137/1.9781611975994.13}}}
}

@article{Darmawan_2024, title={Low-depth random {Clifford} circuits for quantum coding against {Pauli} noise using a tensor-network decoder}, volume={6}, ISSN={2643-1564}, url={http://dx.doi.org/10.1103/PhysRevResearch.6.023055}, DOI={10.1103/physrevresearch.6.023055}, number={2}, journal={Physical Review Research}, publisher={American Physical Society (APS)}, author={Darmawan, Andrew S. and Nakata, Yoshifumi and Tamiya, Shiro and Yamasaki, Hayata}, year={2024}, month=Apr,
  pages={023055},
  note={DOI: \href{https://doi.org/10.1103/PhysRevResearch.6.023055}{\nolinkurl{10.1103/PhysRevResearch.6.023055}}}
}

@article{Liu_2026,
  title = {Approximate Quantum Error Correction with {1D} Log-Depth Circuits},
  author = {Liu, Guoding and Du, Zhenyu and Liu, Zi-Wen and Ma, Xiongfeng},
  journal = {PRX Quantum},
  volume = {7},
  number = {1},
  pages = {010331},
  numpages = {76},
  year = {2026},
  month = {Feb},
  publisher = {American Physical Society},
  doi = {10.1103/7rzk-2jyh},
  url = {https://link.aps.org/doi/10.1103/7rzk-2jyh},
  note={DOI: \href{https://doi.org/10.1103/7rzk-2jyh}{\nolinkurl{10.1103/7rzk-2jyh}}}
}

@INPROCEEDINGS{Brown_2013,
  author={Brown, Winton and Fawzi, Omar},
  booktitle={2013 IEEE International Symposium on Information Theory}, 
  title={Short random circuits define good quantum error correcting codes}, 
  year={2013},
  volume={},
  number={},
  pages={346-350},
  doi={10.1109/ISIT.2013.6620245},
  note={DOI: \href{https://doi.org/10.1109/ISIT.2013.6620245}{\nolinkurl{10.1109/ISIT.2013.6620245}}}
}

@article{Tamiya_2026, title={Fault-tolerant quantum computation with polylogarithmic time and constant space overheads}, volume={22}, ISSN={1745-2481}, url={http://dx.doi.org/10.1038/s41567-025-03102-5}, DOI={10.1038/s41567-025-03102-5}, number={1}, journal={Nature Physics}, publisher={Springer Science and Business Media LLC}, author={Tamiya, Shiro and Koashi, Masato and Yamasaki, Hayata}, year={2026}, month=jan, pages={27--32},
  note={DOI: \href{https://doi.org/10.1038/s41567-025-03102-5}{\nolinkurl{10.1038/s41567-025-03102-5}}}
}

@phdthesis{Gottesman_1997,
  doi = {10.7907/RZR7-DT72},
  url = {https://resolver.caltech.edu/CaltechETD:etd-07162004-113028},
  author = {Gottesman, Daniel},
  language = {en},
  title = {Stabilizer Codes and Quantum Error Correction},
  school = {California Institute of Technology},
  year = {1997},
  copyright = {No commercial reproduction, distribution, display or performance rights in this work are provided.},
  note={DOI: \href{https://doi.org/10.7907/RZR7-DT72}{\nolinkurl{10.7907/RZR7-DT72}}}
}

@article{Barenco_1995, title={Elementary gates for quantum computation}, volume={52}, ISSN={1094-1622}, url={http://dx.doi.org/10.1103/PhysRevA.52.3457}, DOI={10.1103/physreva.52.3457}, number={5}, journal={Physical Review A}, publisher={American Physical Society (APS)}, author={Barenco, Adriano and Bennett, Charles H. and Cleve, Richard and DiVincenzo, David P. and Margolus, Norman and Shor, Peter and Sleator, Tycho and Smolin, John A. and Weinfurter, Harald}, year={1995}, month=Nov, pages={3457--3467},
  note={DOI: \href{https://doi.org/10.1103/PhysRevA.52.3457}{\nolinkurl{10.1103/PhysRevA.52.3457}}}
}

@article{Aaronson_2004, title={Improved simulation of stabilizer circuits}, volume={70}, ISSN={1094-1622}, url={http://dx.doi.org/10.1103/PhysRevA.70.052328}, DOI={10.1103/physreva.70.052328}, number={5}, journal={Physical Review A}, publisher={American Physical Society (APS)}, author={Aaronson, Scott and Gottesman, Daniel}, year={2004}, month=Nov,
  pages={052328},
  note={DOI: \href{https://doi.org/10.1103/PhysRevA.70.052328}{\nolinkurl{10.1103/PhysRevA.70.052328}}}
}

@article{Bravyi_2005, title={Universal quantum computation with ideal {Clifford} gates and noisy ancillas}, volume={71}, ISSN={1094-1622}, url={http://dx.doi.org/10.1103/PhysRevA.71.022316}, DOI={10.1103/physreva.71.022316}, number={2}, journal={Physical Review A}, publisher={American Physical Society (APS)}, author={Bravyi, Sergey and Kitaev, Alexei}, year={2005}, month=Feb,
  pages={022316},
  note={DOI: \href{https://doi.org/10.1103/PhysRevA.71.022316}{\nolinkurl{10.1103/PhysRevA.71.022316}}}
}

@article{Dankert_2009, title={Exact and approximate unitary 2-designs and their application to fidelity estimation}, volume={80}, ISSN={1094-1622}, url={http://dx.doi.org/10.1103/PhysRevA.80.012304}, DOI={10.1103/physreva.80.012304}, number={1}, journal={Physical Review A}, publisher={American Physical Society (APS)}, author={Dankert, Christoph and Cleve, Richard and Emerson, Joseph and Livine, Etera}, year={2009}, month=jul,
  pages={012304},
  note={DOI: \href{https://doi.org/10.1103/PhysRevA.80.012304}{\nolinkurl{10.1103/PhysRevA.80.012304}}}
}

@article{Webb_2016, title={The {Clifford} group forms a unitary 3-design}, volume={16}, ISSN={1533-7146}, url={http://dx.doi.org/10.26421/QIC16.15-16-8}, DOI={10.26421/qic16.15-16-8}, number={15\&16}, journal={Quantum Information and Computation}, publisher={Rinton Press}, author={Webb, Zak}, year={2016}, month=Nov, pages={1379--1400},
  note={DOI: \href{https://doi.org/10.26421/QIC16.15-16-8}{\nolinkurl{10.26421/QIC16.15-16-8}}}
}

@article{Zhu_2017, title={Multiqubit {Clifford} groups are unitary 3-designs}, volume={96}, ISSN={2469-9934}, url={http://dx.doi.org/10.1103/PhysRevA.96.062336}, DOI={10.1103/physreva.96.062336}, number={6}, journal={Physical Review A}, publisher={American Physical Society (APS)}, author={Zhu, Huangjun}, year={2017}, month=Dec,
  pages={062336},
  note={DOI: \href{https://doi.org/10.1103/PhysRevA.96.062336}{\nolinkurl{10.1103/PhysRevA.96.062336}}}
}

@article{Knill_2008, title={Randomized benchmarking of quantum gates}, volume={77}, ISSN={1094-1622}, url={http://dx.doi.org/10.1103/PhysRevA.77.012307}, DOI={10.1103/physreva.77.012307}, number={1}, journal={Physical Review A}, publisher={American Physical Society (APS)}, author={Knill, E. and Leibfried, D. and Reichle, R. and Britton, J. and Blakestad, R. B. and Jost, J. D. and Langer, C. and Ozeri, R. and Seidelin, S. and Wineland, D. J.}, year={2008}, month=Jan,
  pages={012307},
  note={DOI: \href{https://doi.org/10.1103/PhysRevA.77.012307}{\nolinkurl{10.1103/PhysRevA.77.012307}}}
}

@article{Huang_2020, title={Predicting many properties of a quantum system from very few measurements}, volume={16}, ISSN={1745-2481}, url={http://dx.doi.org/10.1038/s41567-020-0932-7}, DOI={10.1038/s41567-020-0932-7}, number={10}, journal={Nature Physics}, publisher={Springer Science and Business Media LLC}, author={Huang, Hsin-Yuan and Kueng, Richard and Preskill, John}, year={2020}, month=oct, pages={1050--1057},
  note={DOI: \href{https://doi.org/10.1038/s41567-020-0932-7}{\nolinkurl{10.1038/s41567-020-0932-7}}}
}

@article{Hayden_2007, title={Black holes as mirrors: quantum information in random subsystems}, volume={2007}, ISSN={1029-8479}, url={http://dx.doi.org/10.1088/1126-6708/2007/09/120}, DOI={10.1088/1126-6708/2007/09/120}, number={09}, journal={Journal of High Energy Physics}, publisher={Springer Science and Business Media LLC}, author={Hayden, Patrick and Preskill, John}, year={2007}, month=sep, pages={120},
  note={DOI: \href{https://doi.org/10.1088/1126-6708/2007/09/120}{\nolinkurl{10.1088/1126-6708/2007/09/120}}}
}

@article{Gullans_2021, title={Quantum Coding with Low-Depth Random Circuits}, volume={11}, ISSN={2160-3308}, url={http://dx.doi.org/10.1103/PhysRevX.11.031066}, DOI={10.1103/physrevx.11.031066}, number={3}, journal={Physical Review X}, publisher={American Physical Society (APS)}, author={Gullans, Michael J. and Krastanov, Stefan and Huse, David A. and Jiang, Liang and Flammia, Steven T.}, year={2021}, month=sep,
  pages={031066},
  note={DOI: \href{https://doi.org/10.1103/PhysRevX.11.031066}{\nolinkurl{10.1103/PhysRevX.11.031066}}}
}

@article{Nahum_2017, title={Quantum Entanglement Growth under Random Unitary Dynamics}, volume={7}, ISSN={2160-3308}, url={http://dx.doi.org/10.1103/PhysRevX.7.031016}, DOI={10.1103/physrevx.7.031016}, number={3}, journal={Physical Review X}, publisher={American Physical Society (APS)}, author={Nahum, Adam and Ruhman, Jonathan and Vijay, Sagar and Haah, Jeongwan}, year={2017}, month=jul,
  pages={031016},
  note={DOI: \href{https://doi.org/10.1103/PhysRevX.7.031016}{\nolinkurl{10.1103/PhysRevX.7.031016}}}
}

@article{Hayden_2008, title={A Decoupling Approach to the Quantum Capacity}, volume={15}, ISSN={1793-7191}, url={http://dx.doi.org/10.1142/S1230161208000043}, DOI={10.1142/s1230161208000043}, number={01}, journal={Open Systems \& Information Dynamics}, publisher={World Scientific Pub Co Pte Ltd}, author={Hayden, Patrick and Horodecki, Michał and Winter, Andreas and Yard, Jon}, year={2008}, month=Mar, pages={7--19},
  note={DOI: \href{https://doi.org/10.1142/S1230161208000043}{\nolinkurl{10.1142/S1230161208000043}}}
}

@phdthesis{Dupuis_2010,
  author = {Dupuis, Frédéric},
  title = {The decoupling approach to quantum information theory},
  school = {Université de Montréal},
  year = {2009},
  url = {https://arxiv.org/abs/1004.1641},
  doi = {10.48550/arXiv.1004.1641},
  note = {\href{https://arxiv.org/abs/1004.1641}{arXiv:1004.1641} (2010)}
}

@article{Proctor_2019,
  title = {Direct Randomized Benchmarking for Multiqubit Devices},
  author = {Proctor, Timothy J. and Carignan-Dugas, Arnaud and Rudinger, Kenneth and Nielsen, Erik and Blume-Kohout, Robin and Young, Kevin},
  journal = {Phys. Rev. Lett.},
  volume = {123},
  number = {3},
  pages = {030503},
  numpages = {7},
  year = {2019},
  month = {Jul},
  publisher = {American Physical Society},
  doi = {10.1103/PhysRevLett.123.030503},
  url = {https://link.aps.org/doi/10.1103/PhysRevLett.123.030503},
  note={DOI: \href{https://doi.org/10.1103/PhysRevLett.123.030503}{\nolinkurl{10.1103/PhysRevLett.123.030503}}}
}

@article{Magesan_2012,
  title = {Characterizing quantum gates via randomized benchmarking},
  author = {Magesan, Easwar and Gambetta, Jay M. and Emerson, Joseph},
  journal = {Phys. Rev. A},
  volume = {85},
  number = {4},
  pages = {042311},
  numpages = {16},
  year = {2012},
  month = {Apr},
  publisher = {American Physical Society},
  doi = {10.1103/PhysRevA.85.042311},
  url = {https://link.aps.org/doi/10.1103/PhysRevA.85.042311},
  note={DOI: \href{https://doi.org/10.1103/PhysRevA.85.042311}{\nolinkurl{10.1103/PhysRevA.85.042311}}}
}

@article{Helsen_2019,
  title = {Multiqubit randomized benchmarking using few samples},
  author = {Helsen, Jonas and Wallman, Joel J. and Flammia, Steven T. and Wehner, Stephanie},
  journal = {Phys. Rev. A},
  volume = {100},
  number = {3},
  pages = {032304},
  numpages = {31},
  year = {2019},
  month = {Sep},
  publisher = {American Physical Society},
  doi = {10.1103/PhysRevA.100.032304},
  url = {https://link.aps.org/doi/10.1103/PhysRevA.100.032304},
  note={DOI: \href{https://doi.org/10.1103/PhysRevA.100.032304}{\nolinkurl{10.1103/PhysRevA.100.032304}}}
}

@article{Malcolm_2026, title={Computing efficiently in {QLDPC} codes}, volume={17}, ISSN={2041-1723}, url={http://dx.doi.org/10.1038/s41467-026-73061-9}, DOI={10.1038/s41467-026-73061-9}, number={1}, journal={Nature Communications}, publisher={Springer Science and Business Media LLC}, author={Malcolm, Alexander J. and Glaudell, Andrew N. and Fuentes, Patricio and Chandra, Daryus and Schotte, Alexis and DeLisle, Colby and Haenel, Rafael and Ebrahimi, Amir and Roffe, Joschka and Quintavalle, Armanda O. and Beale, Stefanie J. and Lee-Hone, Nicholas R. and Simmons, Stephanie}, year={2026}, month=May,
  pages={7286},
  note={DOI: \href{https://doi.org/10.1038/s41467-026-73061-9}{\nolinkurl{10.1038/s41467-026-73061-9}}}
}

@article{Shende_2006, title={Synthesis of quantum-logic circuits}, volume={25}, ISSN={1937-4151}, url={http://dx.doi.org/10.1109/TCAD.2005.855930}, DOI={10.1109/tcad.2005.855930}, number={6}, journal={IEEE Transactions on Computer-Aided Design of Integrated Circuits and Systems}, publisher={Institute of Electrical and Electronics Engineers (IEEE)}, author={Shende, V.V. and Bullock, S.S. and Markov, I.L.}, year={2006}, month=jun, pages={1000--1010},
  note={DOI: \href{https://doi.org/10.1109/TCAD.2005.855930}{\nolinkurl{10.1109/TCAD.2005.855930}}}
}

@article{Dawson_2006, title={The {Solovay-Kitaev} algorithm}, volume={6}, ISSN={1533-7146}, url={http://dx.doi.org/10.26421/qic6.1-6}, DOI={10.26421/qic6.1-6}, number={1}, journal={Quantum Information and Computation}, publisher={Rinton Press}, author={Dawson, C.M. and Nielsen, M.A.}, year={2006}, month=Jan, pages={81--95},
  note={DOI: \href{https://doi.org/10.26421/qic6.1-6}{\nolinkurl{10.26421/qic6.1-6}}}
}

@article{Cole_2001, title={Edge-Coloring Bipartite Multigraphs in {$O(E\log D)$} Time}, volume={21}, ISSN={1439-6912}, url={http://dx.doi.org/10.1007/s004930170002}, DOI={10.1007/s004930170002}, number={1}, journal={Combinatorica}, publisher={Springer Science and Business Media LLC}, author={Cole, Richard and Ost, Kirstin and Schirra, Stefan}, year={2001}, month=Jan, pages={5--12},
  note={DOI: \href{https://doi.org/10.1007/s004930170002}{\nolinkurl{10.1007/s004930170002}}}
}

@article{Alon_2003,
author = {Alon, Noga},
title = {A simple algorithm for edge-coloring bipartite multigraphs},
year = {2003},
issue_date = {31 March 2003},
publisher = {Elsevier North-Holland, Inc.},
address = {USA},
volume = {85},
number = {6},
issn = {0020-0190},
url = {https://doi.org/10.1016/S0020-0190(02)00446-5},
doi = {10.1016/S0020-0190(02)00446-5},
journal = {Inf. Process. Lett.},
month = mar,
pages = {301--302},
numpages = {2},
  note={DOI: \href{https://doi.org/10.1016/S0020-0190(02)00446-5}{\nolinkurl{10.1016/S0020-0190(02)00446-5}}}
}

@article{Konig_1916, title={{Über Graphen und ihre Anwendung auf Determinantentheorie und Mengenlehre}}, volume={77}, ISSN={1432-1807}, url={http://dx.doi.org/10.1007/BF01456961}, DOI={10.1007/bf01456961}, number={4}, journal={Mathematische Annalen}, publisher={Springer Science and Business Media LLC}, author={König, Dénes}, year={1916}, month=Dec, pages={453--465},
  note={DOI: \href{https://doi.org/10.1007/BF01456961}{\nolinkurl{10.1007/BF01456961}}}
}

@incollection{Doerr_2019, title={Probabilistic Tools for the Analysis of Randomized Optimization Heuristics}, ISBN={9783030294144}, ISSN={1619-7127}, url={http://dx.doi.org/10.1007/978-3-030-29414-4_1}, DOI={10.1007/978-3-030-29414-4_1}, booktitle={Theory of Evolutionary Computation}, publisher={Springer International Publishing}, author={Doerr, Benjamin}, year={2020}, pages={1--87},
  editor={Benjamin Doerr and Frank Neumann},
  note={DOI: \href{https://doi.org/10.1007/978-3-030-29414-4_1}{\nolinkurl{10.1007/978-3-030-29414-4_1}}}
}

@article{Brugiere_2025,
  doi = {10.22331/q-2025-01-14-1589},
  url = {https://doi.org/10.22331/q-2025-01-14-1589},
  title = {A graph-state based synthesis framework for {C}lifford isometries},
  author = {Goubault de Brugi{\`{e}}re, Timoth{\'{e}}e and Martiel, Simon and Vuillot, Christophe},
  journal = {{Quantum}},
  issn = {2521-327X},
  publisher = {{Verein zur F{\"{o}}rderung des Open Access Publizierens in den Quantenwissenschaften}},
  volume = {9},
  pages = {1589},
  month = jan,
  year = {2025},
  note={DOI: \href{https://doi.org/10.22331/q-2025-01-14-1589}{\nolinkurl{10.22331/q-2025-01-14-1589}}}
}

@article{van_den_Berg_2020, title={Circuit optimization of {Hamiltonian} simulation by simultaneous diagonalization of {Pauli} clusters}, volume={4}, ISSN={2521-327X}, url={http://dx.doi.org/10.22331/q-2020-09-12-322}, DOI={10.22331/q-2020-09-12-322}, journal={Quantum}, publisher={Verein zur Forderung des Open Access Publizierens in den Quantenwissenschaften}, author={van den Berg, Ewout and Temme, Kristan}, year={2020}, month=sep, pages={322},
  note={DOI: \href{https://doi.org/10.22331/q-2020-09-12-322}{\nolinkurl{10.22331/q-2020-09-12-322}}}
}

@article{Miller_2024, title={Hardware-tailored diagonalization circuits}, volume={10}, ISSN={2056-6387}, url={http://dx.doi.org/10.1038/s41534-024-00901-1}, DOI={10.1038/s41534-024-00901-1}, number={1}, journal={npj Quantum Information}, publisher={Springer Science and Business Media LLC}, author={Miller, Daniel and Fischer, Laurin E. and Levi, Kyano and Kuehnke, Eric J. and Sokolov, Igor O. and Barkoutsos, Panagiotis Kl. and Eisert, Jens and Tavernelli, Ivano}, year={2024}, month=Nov,
  pages={122},
  note={DOI: \href{https://doi.org/10.1038/s41534-024-00901-1}{\nolinkurl{10.1038/s41534-024-00901-1}}}
}

@article{Gu_2026, title={Constant Overhead Entanglement Distillation via Scrambling}, volume={136}, ISSN={1079-7114}, url={http://dx.doi.org/10.1103/3q4z-llv8}, DOI={10.1103/3q4z-llv8}, number={11}, journal={Physical Review Letters}, publisher={American Physical Society (APS)}, author={Gu, Andi and Leone, Lorenzo and Goodenough, Kenneth and Khatri, Sumeet}, year={2026}, month=Mar,
  pages={110805},
  note={DOI: \href{https://doi.org/10.1103/3q4z-llv8}{\nolinkurl{10.1103/3q4z-llv8}}}
}

@misc{Aharonov_2017,
      title={Interactive Proofs for Quantum Computations}, 
      howpublished = {\href{https://arxiv.org/abs/1704.04487}{arXiv:1704.04487}},
      author={Dorit Aharonov and Michael Ben-Or and Elad Eban and Urmila Mahadev},
      year={2017},
      eprint={1704.04487},
      archivePrefix={arXiv},
      primaryClass={quant-ph},
      url={https://arxiv.org/abs/1704.04487}, 
}

@article{DiVincenzo_2002, title={Quantum data hiding}, volume={48}, ISSN={0018-9448}, url={http://dx.doi.org/10.1109/18.985948}, DOI={10.1109/18.985948}, number={3}, journal={IEEE Transactions on Information Theory}, publisher={Institute of Electrical and Electronics Engineers (IEEE)}, author={DiVincenzo, D.P. and Leung, D.W. and Terhal, B.M.}, year={2002}, month=Mar, pages={580--598},
  note={DOI: \href{https://doi.org/10.1109/18.985948}{\nolinkurl{10.1109/18.985948}}}
}

@article{Park_2025,
  title = {Resource-efficient shadow tomography using equatorial stabilizer measurements},
  author = {Park, Guedong and Teo, Yong Siah and Jeong, Hyunseok},
  journal = {Phys. Rev. Res.},
  volume = {7},
  number = {3},
  pages = {033097},
  numpages = {25},
  year = {2025},
  month = {Jul},
  publisher = {American Physical Society},
  doi = {10.1103/9pbp-jzr9},
  url = {https://link.aps.org/doi/10.1103/9pbp-jzr9},
  note={DOI: \href{https://doi.org/10.1103/9pbp-jzr9}{\nolinkurl{10.1103/9pbp-jzr9}}}
}

@article{Li_2025,
  title = {Nearly Query-Optimal Classical Shadow Estimation of Unitary Channels},
  author = {Li, Zihao and Yi, Changhao and Zhou, You and Zhu, Huangjun},
  journal = {PRX Quantum},
  volume = {6},
  number = {3},
  pages = {030366},
  numpages = {40},
  year = {2025},
  month = {Sep},
  publisher = {American Physical Society},
  doi = {10.1103/wccm-zys6},
  url = {https://link.aps.org/doi/10.1103/wccm-zys6},
  note={DOI: \href{https://doi.org/10.1103/wccm-zys6}{\nolinkurl{10.1103/wccm-zys6}}}
}

@book{Lidl_1996, title={Finite Fields}, ISBN={9780511525926}, url={http://dx.doi.org/10.1017/CBO9780511525926}, DOI={10.1017/cbo9780511525926}, publisher={Cambridge University Press}, author={Lidl, Rudolf and Niederreiter, Harald}, year={1996}, month=Oct,
  edition={Second},
  note={DOI: \href{https://doi.org/10.1017/CBO9780511525926}{\nolinkurl{10.1017/CBO9780511525926}}}
}

@article{Yamasaki_2024, title={Time-Efficient Constant-Space-Overhead Fault-Tolerant Quantum Computation}, volume={20}, ISSN={1745-2481}, url={http://dx.doi.org/10.1038/s41567-023-02325-8}, DOI={10.1038/s41567-023-02325-8}, number={2}, journal={Nature Physics}, publisher={Springer Science and Business Media LLC}, author={Yamasaki, Hayata and Koashi, Masato}, year={2024}, month=feb, pages={247--253},
  note={DOI: \href{https://doi.org/10.1038/s41567-023-02325-8}{\nolinkurl{10.1038/s41567-023-02325-8}}}
}

@article{Wills_2025, title={Constant-overhead magic state distillation}, volume={21}, ISSN={1745-2481}, url={http://dx.doi.org/10.1038/s41567-025-03026-0}, DOI={10.1038/s41567-025-03026-0}, number={11}, journal={Nature Physics}, publisher={Springer Science and Business Media LLC}, author={Wills, Adam and Hsieh, Min-Hsiu and Yamasaki, Hayata}, year={2025}, month=nov, pages={1842--1846},
  note={DOI: \href{https://doi.org/10.1038/s41567-025-03026-0}{\nolinkurl{10.1038/s41567-025-03026-0}}}
}

@inproceedings{Nguyen_2025, series={STOC ’25}, title={Quantum Fault Tolerance with Constant-Space and Logarithmic-Time Overheads}, url={http://dx.doi.org/10.1145/3717823.3718318}, DOI={10.1145/3717823.3718318}, booktitle={Proceedings of the 57th Annual ACM Symposium on Theory of Computing}, publisher={ACM}, author={Nguyen, Quynh T. and Pattison, Christopher A.}, year={2025}, month=jun, pages={730--737}, collection={STOC ’25},
  note={DOI: \href{https://doi.org/10.1145/3717823.3718318}{\nolinkurl{10.1145/3717823.3718318}}}
}

@article{Van_den_Nest_2004,
  author  = {Van den Nest, Maarten and Dehaene, Jeroen and De Moor, Bart},
  title   = {Graphical description of the action of local {Clifford} transformations on graph states},
  journal = {Physical Review A},
  volume  = {69},
  issue  = {2},
  pages   = {022316},
  year    = {2004},
  month   = feb,
  doi     = {10.1103/PhysRevA.69.022316},
  url     = {https://doi.org/10.1103/PhysRevA.69.022316},
  note    = {DOI: \href{https://doi.org/10.1103/PhysRevA.69.022316}{\nolinkurl{10.1103/PhysRevA.69.022316}}}
}

@misc{folkertsma_2026,
      title={Fast {Cliffords} When Your Quantum Memory Is Full}, 
      howpublished = {\href{https://arxiv.org/abs/2609.40144}{arXiv:2609.40144}},
      author={Marten Folkertsma and Ian Mertz and Sergii Strelchuk and Sathyawageeswar Subramanian},
      year={2026},
      eprint={2609.40144},
      archivePrefix={arXiv},
      primaryClass={quant-ph},
      url={https://arxiv.org/abs/2609.40144}, 
}

@article{Maslov_2023, title={{CNOT} circuits need little help to implement arbitrary {Hadamard}-free {Clifford} transformations they generate}, volume={9}, ISSN={2056-6387}, url={http://dx.doi.org/10.1038/s41534-023-00760-2}, DOI={10.1038/s41534-023-00760-2}, number={1}, journal={npj Quantum Information}, publisher={Springer Science and Business Media LLC}, author={Maslov, Dmitri and Yang, Willers}, year={2023}, month=sep,
  pages={96},
  note={DOI: \href{https://doi.org/10.1038/s41534-023-00760-2}{\nolinkurl{10.1038/s41534-023-00760-2}}}
}

@misc{Maslov_2026,
      title={Shallow {Clifford} circuits on square lattices}, 
      howpublished = {\href{https://arxiv.org/abs/2611.19671}{arXiv:2611.19671}},
      author={Dmitri Maslov},
      year={2026},
      eprint={2611.19671},
      archivePrefix={arXiv},
      primaryClass={quant-ph},
      url={https://arxiv.org/abs/2611.19671}, 
}

@article{Moore_2001, title={Parallel Quantum Computation and Quantum Codes}, volume={31}, ISSN={1095-7111}, url={http://dx.doi.org/10.1137/S0097539799355053}, DOI={10.1137/s0097539799355053}, number={3}, journal={SIAM Journal on Computing}, publisher={Society for Industrial \& Applied Mathematics (SIAM)}, author={Moore, Cristopher and Nilsson, Martin}, year={2001}, month=Jan, pages={799--815},
  note={DOI: \href{https://doi.org/10.1137/S0097539799355053}{\nolinkurl{10.1137/S0097539799355053}}}
}

@misc{li_2026,
      title={Preparation of {Hamming}-Weight-Preserving Quantum States with Log-Depth Quantum Circuits}, 
      howpublished = {\href{https://arxiv.org/abs/2508.14470v2}{arXiv:2508.14470v2}},
      author={Yu Li and Guojing Tian and Xiaoyu He and Junhong Nie and Jiadong Zhu and Xiaoming Sun},
      year={2026},
      eprint={2508.14470v2},
      archivePrefix={arXiv},
      primaryClass={quant-ph},
      url={https://arxiv.org/abs/2508.14470v2}, 
}

@article{Hopcroft_1973,
  author  = {John E. Hopcroft and Richard M. Karp},
  title   = {An {$n^{5/2}$} Algorithm for Maximum Matchings in Bipartite Graphs},
  journal = {SIAM Journal on Computing},
  volume  = {2},
  number  = {4},
  pages   = {225--231},
  year    = {1973},
  doi     = {10.1137/0202019},
  note={DOI: \href{https://doi.org/10.1137/0202019}{\nolinkurl{10.1137/0202019}}}
}

@misc{qpic,
title={qpic},
howpublished = {\url{https://github.com/qpic/qpic}},
year={2016},
}

\end{document}